\documentclass[11pt]{article}

\usepackage[margin=1in]{geometry}
\usepackage{amsmath,amsfonts,amsthm}
\usepackage{algorithm}
\usepackage{array}
\usepackage{textcomp}
\usepackage{stfloats}
\usepackage{url}
\usepackage{verbatim}
\usepackage{graphicx}
\usepackage{enumitem}
\usepackage{authblk}
\usepackage{hyperref}

\usepackage[utf8]{inputenc}
\usepackage{textcomp}
\DeclareUnicodeCharacter{0302}{\^{} }

\usepackage{booktabs}
\usepackage{multirow}
\usepackage{tabularx}
\usepackage{array}

\usepackage{xspace}

\usepackage[noend]{algpseudocode}

\usepackage{booktabs}   
\usepackage{multirow}   
\usepackage{siunitx}
\usepackage{subcaption}
\usepackage{adjustbox}

\newtheorem{theorem} {Theorem} [section]
\newtheorem{corollary} [theorem] {Corollary}
\newtheorem{proposition}{Proposition}
\newtheorem{lemma}{Lemma}

\usepackage{mathtools}

\newcommand{\fpr}[1]{\mathopen{}\left(#1\right)}

\DeclareRobustCommand{\dispfunc}[2]{%
	\ensuremath{%
		\ifthenelse{\equal{#2}{}}%
			{\mathit{#1}}%
			{\mathit{#1}\fpr{#2}}}}

\usepackage{tikz}

\usetikzlibrary{shapes,arrows.meta}

\usepackage{amsmath,amssymb,pifont}
\usetikzlibrary{arrows.meta,calc}

\definecolor{grTeam}{HTML}{14808A}     
\definecolor{grTeamFill}{HTML}{D3EBEC}
\definecolor{grPair}{HTML}{A83279}     
\definecolor{grMute}{HTML}{7C7C7C}     
\definecolor{grMuteFill}{HTML}{E6E6E6}
\definecolor{grSlate}{HTML}{5F7B9C}    
\definecolor{grSlateFill}{HTML}{DDE5EF} 
\definecolor{grSand}{HTML}{A1824A}     
\definecolor{grSandFill}{HTML}{F1E8D6}
\definecolor{grInk}{HTML}{1F1F1F}

\providecommand{\Rany}{\mathcal{R}_{\mathrm{any}}}
\providecommand{\Rpart}{\mathcal{R}_{\mathrm{part}}}
\providecommand{\Rall}{\mathcal{R}_{\mathrm{all}}}
\providecommand{\rwt}{r_{\mathrm{wt}}}

\pgfdeclarelayer{hullfill}\pgfdeclarelayer{hullline}\pgfdeclarelayer{fan}
\pgfsetlayers{hullfill,hullline,fan,main}

\tikzset{
  person/.style={circle,draw=grInk,fill=white,line width=.6pt,
                 minimum size=5.4mm,inner sep=0pt,font=\small},
  msg/.style={draw=#1,line width=.9pt,
              -{Stealth[length=2mm,width=1.6mm]}},
  ttl/.style={font=\small\bfseries,text=grInk,inner sep=0pt},
  sub/.style={font=\footnotesize,text=grInk!80,inner sep=0pt},
}

\newcommand{\hulltri}[5][]{%
  \path[#1] let \p1=(#2.center), \p2=(#3.center), \p3=(#4.center),
    \n{sg}={ifthenelse((\x2-\x1)*(\y3-\y2)-(\y2-\y1)*(\x3-\x2)>0,1,-1)},
    \n{a}={atan2(\y2-\y1,\x2-\x1)},
    \n{b}={atan2(\y3-\y2,\x3-\x2)},
    \n{c}={atan2(\y1-\y3,\x1-\x3)},
    \n{da}={\n{sg}*Mod(\n{sg}*(\n{b}-\n{a}),360)},
    \n{db}={\n{sg}*Mod(\n{sg}*(\n{c}-\n{b}),360)},
    \n{dc}={\n{sg}*Mod(\n{sg}*(\n{a}-\n{c}),360)} in
    ($(\p1)+({\n{a}-90*\n{sg}}:#5)$) -- ($(\p2)+({\n{a}-90*\n{sg}}:#5)$)
      arc[start angle={\n{a}-90*\n{sg}},delta angle=\n{da},radius=#5]
    -- ($(\p3)+({\n{b}-90*\n{sg}}:#5)$)
      arc[start angle={\n{b}-90*\n{sg}},delta angle=\n{db},radius=#5]
    -- ($(\p1)+({\n{c}-90*\n{sg}}:#5)$)
      arc[start angle={\n{c}-90*\n{sg}},delta angle=\n{dc},radius=#5]
    -- cycle;}

\newcommand{\teamhull}[3]{%
  \begin{pgfonlayer}{hullfill}
    \hulltri[fill=grTeamFill,fill opacity=.7]{#1}{#2}{#3}{4.6mm}
  \end{pgfonlayer}
  \begin{pgfonlayer}{hullline}
    \hulltri[draw=grTeam,line width=.7pt]{#1}{#2}{#3}{4.6mm}
  \end{pgfonlayer}}
\newcommand{\teamhullmute}[4][grMute]{%
  \begin{pgfonlayer}{hullfill}
    \hulltri[fill=#1Fill,fill opacity=.62]{#2}{#3}{#4}{4.6mm}
  \end{pgfonlayer}
  \begin{pgfonlayer}{hullline}
    \hulltri[draw=#1!80,line width=.55pt]{#2}{#3}{#4}{4.6mm}
  \end{pgfonlayer}}

\newcommand{\fan}[4]{%
  \begin{pgfonlayer}{fan}
    \fill[#4!42] (#1.center) -- ++(#2:6.3mm)
        arc[start angle=#2,end angle=#3,radius=6.3mm] -- cycle;
    \draw[#4,line width=.9pt] ($(#1.center)+(#2:6.3mm)$)
        arc[start angle=#2,end angle=#3,radius=6.3mm];
  \end{pgfonlayer}}

\newcommand{\people}{%
  \node[person] (s) at (0,0)        {$s$};
  \node[person] (a) at (1.5,1.05)   {$a$};
  \node[person] (b) at (1.5,-1.05)  {$b$};
  \node[person] (c) at (-1.5,-1.05) {$c$};
  \node[person] (d) at (-1.5,1.05)  {$d$};}

\newcommand{\sixarrows}[6]{%
  \draw[msg=#1] (s.57)  -- (a.193);
  \draw[msg=#2] (s)     -- (b);
  \draw[msg=#3] (s)     -- (c);
  \draw[msg=#4] (s)     -- (d);
  \draw[msg=#5] (a.237) -- (s.13);
  \draw[msg=#6] (a)     -- (b);}

\title{Measuring and Predicting Group Reciprocity in Higher-Order Interaction Networks}

\author[1]{Vedangi Bengali}
\author[1]{Nate Veldt}

\affil[1]{Department of Computer Science and Engineering, Texas A\&M University}

\date{}

\begin{document}

\maketitle

\begin{abstract}
Group interactions such as emails, chats, and social media posts often involve one member addressing a team, followed by responses from others. Understanding these team dynamics and how they evolve requires understanding whether members tend to reciprocate by responding privately to the sender, or addressing the whole group   or not responding at all. In this paper, we study this tendency by distinguishing these forms of reciprocity and investigate whether group structure helps us explain and predict response behaviors.
    
To this aim, we first introduce hypergraph-based measures that quantify group reciprocity based on how many team members engage in group-wide interactions and how frequently they do so. Using these measures, we analyze group-specific reciprocity across nine real-world datasets, and compare them against random hypergraphs that have the same underlying graph representation.
    Next, we study reciprocal response prediction by examining whether recipients of a group interaction respond to the original sender, and whom they include in the response. Our results show that higher-order features provide little additional benefit in predicting whether any response occurs, but substantially improve prediction when the  response involves the exact original group.
\end{abstract}

\noindent\textbf{Keywords:} Directed hypergraphs, group reciprocity, link prediction

\section{Introduction}

Online group communication has become an integral part of modern social and professional life. Tools such as group emails, messaging platforms, discussion boards, and social media make it easier for people to communicate within groups. 
However, individuals differ in how they engage in group interactions. Some actively participate in group-wide conversations, while others prefer to communicate more privately with specific members. This raises two related questions: who is likely to respond to a group interaction? and  whom will they include in the response? For example, a recipient of a group email can choose to respond privately to the sender, or use `Reply-All' to address the whole group, or choose to not respond at all. What aspects of interaction patterns can then help us analyze and predict these response behaviors?

Directed graphs have been widely used to model social interactions through pairwise sender--recipient links. 
A central concept in network analysis is \emph{reciprocity}, which quantifies the extent to which directed pairwise interactions are matched by interactions in the opposite direction ~\cite{garlaschelli2004reciprocity, squartini2013weighted}. 
Existing works have used this graph-based reciprocity  to characterize communication patterns across calls, emails, messages, and social-network connections~\cite{akoglu2012quantifying,chowdhary2023temporal}. Reciprocal patterns have also been useful in predicting whether a directed edge would be reciprocated by a reverse edge~\cite{hopcroft2011who, cheng2011predicting}.

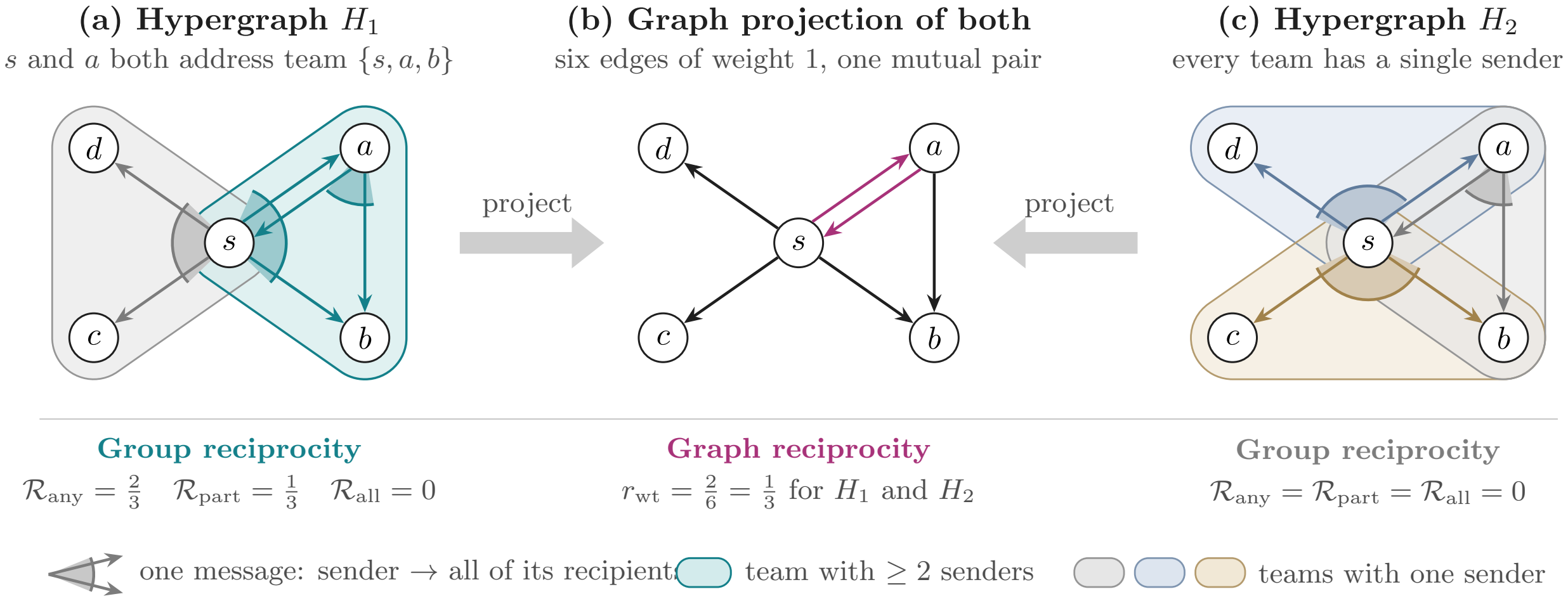
\begin{figure}[htbp]
    \centering
    \resizebox{\textwidth}{!}{%
\begin{tikzpicture}[x=1cm,y=1cm]
  \begin{scope}[shift={(0,0)}]
    \people
    \teamhullmute{s}{c}{d}
    \teamhull{s}{a}{b}
    \fan{s}{-44}{66}{grTeam}     
    \fan{s}{136}{224}{grMute}    
    \fan{a}{228}{279}{grTeam}    
    \sixarrows{grTeam}{grTeam}{grMute}{grMute}{grTeam}{grTeam}
    \node[ttl] at (0,2.45) {(a) Hypergraph $H_1$};
    \node[sub] at (0,2.02) {$s$ and $a$ both address team $\{s,a,b\}$};
  \end{scope}

  \begin{scope}[shift={(6.3,0)}]
    \people
    \sixarrows{grPair}{grInk}{grInk}{grInk}{grPair}{grInk}
    \node[ttl] at (0,2.45) {(b) Graph projection of both};
    \node[sub] at (0,2.02) {six edges of weight 1, one mutual pair};
  \end{scope}

  \begin{scope}[shift={(12.6,0)}]
    \people
    \teamhullmute[grSlate]{s}{a}{d}
    \teamhullmute[grSand]{s}{b}{c}
    \teamhullmute{s}{a}{b}
    \fan{s}{48}{154}{grSlate}    
    \fan{s}{206}{334}{grSand}    
    \fan{a}{228}{279}{grMute}    
    \sixarrows{grSlate}{grSand}{grSand}{grSlate}{grMute}{grMute}
    \node[ttl] at (0,2.45) {(c) Hypergraph $H_2$};
    \node[sub] at (0,2.02) {every team has a single sender};
  \end{scope}

  \draw[grInk!22,line width=2.4mm,-{Triangle[length=3.6mm,width=5.4mm]}]
        (2.55,0) -- (4.15,0);
  \draw[grInk!22,line width=2.4mm,-{Triangle[length=3.6mm,width=5.4mm]}]
        (10.05,0) -- (8.45,0);
  \node[sub] at (3.3,0.42) {project};
  \node[sub] at (9.3,0.42) {project};

  \draw[grInk!25,line width=.4pt] (-2.1,-1.95) -- (14.7,-1.95);
  \node[sub,align=center] at (0,-2.55)
    {\textbf{\textcolor{grTeam}{Group reciprocity}}\\[2pt]
     $\Rany=\tfrac{2}{3}\quad \Rpart=\tfrac{1}{3}\quad \Rall=0$};
  \node[sub,align=center] at (6.3,-2.55)
    {\textbf{\textcolor{grPair}{Graph reciprocity}}\\[2pt]
     $\rwt=\tfrac{2}{6}=\tfrac{1}{3}$ for $H_1$ and $H_2$};
  \node[sub,align=center] at (12.6,-2.55)
    {\textbf{\textcolor{grMute}{Group reciprocity}}\\[2pt]
     $\Rany=\Rpart=\Rall=0$};

  \begin{scope}[shift={(-2.0,-3.65)}]
    \begin{scope}[shift={(0,-0.02)}]
      \fill[grMute!42] (0,0) -- ++(-22:5mm) arc[start angle=-22,end angle=22,radius=5mm] -- cycle;
      \draw[grMute,line width=.9pt] (-22:5mm) arc[start angle=-22,end angle=22,radius=5mm];
      \draw[msg=grMute] (0,0) -- (14:8.5mm);
      \draw[msg=grMute] (0,0) -- (-14:8.5mm);
    \end{scope}
    \node[sub,anchor=west] at (1.0,0) {one message: sender $\to$ all of its recipients};
    \draw[grTeam,line width=.6pt,fill=grTeamFill,rounded corners=1.5mm] (6.95,-0.16) rectangle (7.55,0.16);
    \node[sub,anchor=west] at (7.7,0) {team with $\geq 2$ senders};
    \foreach \x/\c in {11.35/grMute,12.02/grSlate,12.69/grSand}{
      \draw[\c!80,line width=.55pt,fill=\c Fill,rounded corners=1.5mm] (\x,-0.16) rectangle (\x+0.55,0.16);}
    \node[sub,anchor=west] at (13.38,0) {teams with one sender};
  \end{scope}
\end{tikzpicture}
    }
    \caption{Two hypergraphs $H_1$ and $H_2$, with the same weighted directed graph but different group reciprocity structures.  The quantities $\Rany, \Rpart$ and $\Rall$ represent group reciprocity measures, formally defined in Section~\ref{sec:structural-reci}. }
    \label{fig:same_projection}
\end{figure}

However, representing group interactions as separate pairwise links discards the group information about which recipients were addressed together. It is also possible that different configurations of group interactions produce the same weighted directed graph, making it impossible to differentiate between different groupings. See Figure~\ref{fig:same_projection} for an example where two distinct collections of group messages produce the same directed graph representation.
Hypergraphs
naturally model multiway interactions~\cite{battiston2020networks}, while directed hypergraphs
further capture the direction of information flow from a source set to a destination set. 
Previous studies have demonstrated the importance of recipient groupings in communications~\cite{engel2011clusters,lerner2023relational}, and investigated when higher-order information is useful for higher-order link prediction~\cite{yoon2020how}. We examine the role of group information specifically in predicting reciprocal response behavior. We ask: \emph{when does group structure provide meaningful information beyond pairwise structure, both for determining whether a recipient responds, and whom do they address in their response?}

We investigate this question through two complementary approaches. We first measure higher-order reciprocal organization beyond the pairwise structure. Second,
we evaluate the  additional predictive benefit of adding group-based features to pairwise features when predicting each recipient's response behavior. We summarize our contributions below.

\noindent\textbf{Measuring higher-order reciprocity.} We study \emph{exact-team reciprocity} which is
the extent to which different members initiate interactions addressing the same set of members. We model this phenomenon using \emph{single-sender directed multihypergraphs}, where each interaction is represented by a directed hyperedge with a single sender and a recipient set. We define the team associated with an interaction as the union of sender and recipients. Any interaction within this team is considered reciprocated at the team level when another member of the same team acts as a sender in an interaction involving that exact same team. 
 We first introduce structural measures that assess how broadly and evenly members share the sender role within their teams. These measures distinguish the reciprocal behavior in teams based on whether any, some fraction, or all other members of a team initiate interactions involving that exact team. 
This notion of group reciprocity differs from previous notions of hypergraph reciprocity~\cite{kim2023reciprocity,lotito2026microscale}, which examine the extent to which a directed hyperedge from a source set to a destination set is matched by reverse hyperedges originating from destination nodes. In our notion, we consider reciprocity at the level of the team as a whole, instead of separating source and destination sets.

We next ask whether reducing hyperedges to directed edges already explains this notion of group reciprocity. 
    To this end, we construct null models that generate hypergraphs with randomly shuffled recipient groupings, but that all reduce to the same graph projection. Across nine real-world datasets, we show that higher-order reciprocal structure exists beyond the pairwise structure. We also construct an exponential model that varies the preference for team reciprocity while keeping the pairwise structure fixed.

\noindent\textbf{Predicting reciprocal responses.} In our second approach, we evaluate the predictive power of group features to anticipate  response behaviors. For each recipient in a group interaction, we study three tasks: 
(1) whether the recipient responds to the original sender either individually or in a group context,
(2) whether they respond addressing the exact same team (e.g., whether they ``Reply-All''), and 
(3) assuming the recipient responds, whether they respond in a group which has at least a specified overlap with the original team. Our experiments demonstrate that adding group features to graph-based predictors provides limited additional benefit for task (1), but substantially improves prediction for the two group-specific tasks. This shows that group information is particularly useful when the group composition of the response matters.

\section{Related Work}  

\noindent\textbf{Reciprocity in directed graphs.} Reciprocity in directed graphs characterizes the bidirectionality of interactions~\cite{newman2002email,garlaschelli2004reciprocity}, while extensions~\cite{squartini2011analytical,akoglu2012quantifying} on weighted networks further account for the number of interactions exchanged in both directions. While these works primarily analyze the structural aspects of network organizations, temporal approaches additionally consider the temporal ordering of interactions. Chowdhary et al.~\cite{chowdhary2023temporal} analyzes how frequently two nodes take turns initiating interactions alternately, while  
Safdari et al.~\cite{safdari2022reciprocity} incorporates reciprocity to model dynamic networks. Relational event models (REMs)~\cite{butts2008relational,lerner2013modeling} describe probabilities of interactions for a given timestamp, as a function of past events.

\noindent\textbf{Reciprocity in directed hypergraphs.} More recently, Kim et al.~\cite{kim2022reciprocity,kim2023reciprocity} and Lotito et al.~\cite{lotito2026microscale} introduced  measures that assess how closely a directed hyperedge (from source set to destination set) is matched by hyperedges in the opposite direction. These study the reverse-overlap, i.e., the overlap between source set of interactions in one direction and destination set of those in the opposite direction. Relational hyperevent models~\cite{lerner2023relational,lerner2025modeling,lerner2025modeling} extend the REM framework to probabilistically modeling group interactions, incorporating patterns of past interactions.

\noindent\textbf{Random hypergraph configurations and sampling.} 
Hypergraph configuration models provide null distributions that preserve some selected structural properties, while randomizing other properties. 
Chodrow~\cite{chodrow2020configuration} studied null models for undirected hypergraphs with given  node degrees and hyperedge sizes. Later, Preti et al.~\cite{preti2024higher}  developed null models for directed hypergraphs.
DiNgHy~\cite{abuissa2026dinghy} introduced random ensembles with Markov chain based sampling methods  specifically for non-degenerate directed hypergraphs, in which a node cannot appear in both the source set and destination set of a hyperedge. 
Our null model sampler is inspired  by the DiNgHy framework, but our null model impose stronger constraints on preserving the hypergraph properties.

\noindent\textbf{Exponential network models.} Exponential random graph models assign probabilities to networks by parameterizing on the structural statistics of the network. Holland and Leinhardt~\cite{holland1981exponential} introduced a statistical model that incorporated reciprocity as a parameter for generating directed graphs.
Chatterjee et al.~\cite{chatterjee-random-deg-graphs} studied exponential models using degree sequence as the network statistics. The $\beta$-model~\cite{stasi2014beta} then extended this framework for modeling hypergraphs, while Saracco et al.~\cite{saracco2025entropy} extended the entropy-based approach to hypergraphs by randomizing its incidence matrix.
Our exponential model parametrizes on the exact-team reciprocity, to vary preference on reciprocal group organization in hypergraphs.

\noindent\textbf{Link prediction problem.} Classic link prediction involves predicting future connections based on observed network~\cite{liben2003link,arrar2024comprehensive,xiong2026survey}. A related problem in directed networks is \emph{reciprocal-link prediction}: given a directed $s\to v$ edge, the goal is to predict whether a reverse edge $v \to s $ will appear in the future. Hopcroft et al.~\cite{hopcroft2011who} study this problem in the context of predicting follow-back behavior while Cheng et al.~\cite{cheng2011predicting} predict communications on Twitter.
Benson et al.~\cite{benson2018simplicial} studied an undirected notion of link prediction for higher-order networks by predicting which connected triplets would later participate in a common group interaction. Yoon et al.~\cite{yoon2020how} further investigate when higher-order information improves hyperedge prediction, while Sarker et al.~\cite{sarker2024higher} study when node attributes of a group are useful in higher-order link prediction through simplicial homophily. 
\section{Preliminaries}
\label{sec:prelim}
We now introduce the notation and hypergraph representations used throughout this paper.

\subsection{Single-sender directed multihypergraphs}
\label{sec:dihypergraph-prelim}

We represent interactions using a \emph{single-sender directed multihypergraph} 
$H=(V,E)$, which consists of a node set $V$ and a collection of directed hyperedges $E$. Each hyperedge is written as $e=(s_e,R_e)$ where $s_e$ is the sender and $R_e\subseteq V\setminus\{s\}$ is a nonempty set of recipients. We consider all participants in an interaction as a \emph{team} $T_e =\{s_e\} \cup R_e$, of size  \(
 k_e=|T_e|=1+|R_e|
\). A dyadic interaction has $k_e=2$ and a \emph{group-} or \emph{team-interaction} has $k_e\ge3$.
Distinct hyperedges can have different senders but involve the same team. For example, $(u,\{v,w\})$ and $(v,\{u,w\})$  involve the same team $\{u,v,w\}$. 

The raw datasets we consider consist of timestamped  events $\{(s_i,R_i,t_i)\}_{i=1}^M$ where  $t_i$ is the event time. We consider this temporal view for prediction experiments in Section~\ref{sec:predict}. For structural analysis, we ignore the timestamps, but retain all occurrences of interactions in $H$.
We write $m_H(s,R)$ to denote the multiplicity of $(s,R)$, which is the number of times that exact sender--recipient set interaction occurs. Throughout the paper, we assume that each hyperedge occurrence has a unit weight. Hence $|E| = \sum_{(s,R)}m_H(s,R)$. Equivalently, one may also view the multiplicity $m_H(s,R)$ as an integer weight assigned to the distinct hyperedge $(s,R)$.

We also use a simple unweighted hypergraph which only retains one copy of each distinct sender--recipient-set interaction. This \emph{support hypergraph} of $H$ is:
\[ H^\star=(V,E^\star), \qquad E^\star=\{(s,R):m_H(s,R)>0\}. \]

\smallskip
\noindent\textbf{Edge identifiers.}
Throughout this paper, we assume that each node in $V$ has a unique identifier. On the other hand, individual hyperedge occurrences in multihypergraphs can be represented either with or without identifiers. We call these two scenarios \emph{edge-labeled} and \emph{edge-unlabeled} representations.
The \emph{edge-labeled} representation assigns an identifier to each hyperedge occurrence. In this case the set of hyperedges can be written as:
\[ E_L = \{e_1,\ldots,e_M\}, \qquad e_i=(s_i,R_i). \]
Thus, two hyperedges remain distinct even if \((s_i,R_i) = (s_j,R_j)\). The hyperedges are `labeled' with respect to the identifiers and not the temporal order. 
In the \emph{edge-unlabeled} view, these identifiers are removed. In this case, the hyperedge multiplicities are retained, meaning the unlabeled hyperedge collection $E_U$ is now a multiset.

All hypergraph reciprocity measures we introduce are designed mainly for the edge-unlabeled representation. They are invariant to the permutation of hyperedge identifiers. However, the edge-labeled representation will be convenient for proving results about a random model for hypergraphs in Section~\ref{sec:fix-projection}, as it provides a convenient state space over which we define a probability distribution.

\subsection{Graph projection and graph reciprocity}
In the weighted directed graph projection $G(H) = (V,E_G,w)$, each hyperedge $(s_e,R_e)$ is collapsed to a set of directed edges $(s_e\rightarrow v)$ for every $v \in R_e$. 
The weight $w_{uv}$ of edge $(u,v)$ in $G(H)$ then counts all interactions (including those in groups) in which $u$ addresses $v$. 

For the unweighted graph projection, let 
\( a_{uv} = \mathbf{1}[w_{uv}>0] \). The unweighted graph reciprocity~\cite{garlaschelli2004reciprocity} is then the fraction of directed edges whose reverse edge also exists, and is written as:
\begin{equation}
\label{eq:unweighted-recipricity}
    r_{\mathrm{bin}}(H) = \frac{ \sum_{u\neq v}a_{uv}a_{vu} }{ \sum_{u\neq v}a_{uv} }.
\end{equation}

\noindent Squartini et al.~\cite{squartini2013weighted} define the weighted graph reciprocity  as:
\begin{align}
\label{eq:graph-reciprocity}
     r_{\mathrm{wt}}(H) = \frac{ \sum_{u\neq v}\min\{w_{uv},w_{vu}\} }{ \sum_{u\neq v}w_{uv} } = \frac{ 2\sum_{u<v}\min\{w_{uv},w_{vu}\} }{ \sum_{u<v}(w_{uv}+w_{vu}) }.
\end{align} 
Here, the numerator is the number of edges reciprocated between a node-pair. Both \(r_{\mathrm{bin}}\) and \(r_{\mathrm{wt}}\) lie in \([0,1]\), and \(r_{\mathrm{wt}}\) reduces to \(r_{\mathrm{bin}}\) when all \(w_{uv}\in\{0,1\}\).

Throughout this paper, we will use \textbf{hypergraph} to refer to either the  directed multihypergraph $H$ or its support $H^\star$, as specified by the context. The \textbf{projected graph} refers to the weighted directed graph projection.

\section{New measures of group reciprocity}
\label{sec:structural-reci}

We introduce new notions of \emph{exact-team reciprocity} that generalize $r_{\mathrm{bin}}$ and $r_{\mathrm{wt}}$ and capture the tendency of members to share the sender role within the same team.
{When a node serves as a sender, we view this as taking a turn in serving as a \emph{leader} or \emph{contributor} in a way that benefits the rest of the team. Our goal is to capture the extent to which nodes tend to share and reciprocate this role, especially in the context of group communication.}
Support-based measures are computed on $H^\star$ and record whether different members ever address the team, while multiplicity-aware measures are computed on $H$, and also account for repeated interactions. This mirrors standard measures for graph reciprocity, which are often considered on an unweighted directed graph~\cite{newman2002email,garlaschelli2004reciprocity}, but have also been extended to consider weights and multiplicities~\cite{squartini2013weighted}.

Let $\mathcal{T}$ denote the set of teams across all of $H$. For each team \(T \in \mathcal T\), let $k_T=|T|$ denote its size, and $p_T$  be the number of distinct members that ever appear as senders in a hyperedge on team $T$. 
We write $m_{T,u} = m_H(u,T\setminus\{u\})$ for the number of interactions sent by $u$ to the team $T$, and define $M_T(H)=\sum_{u\in T}m_{T,u}$ as the total number of team-interactions addressed to $T$. For analysis on $H^\star$, we then have $M_T(H^\star) = p_T$, since all hyperedges are distinct. For brevity, we simply use $M_T$ to denote $M_T(H)$ or $M_T(H^\star)$, where the underlying hypergraph is clear from context.

\subsection{Support-based team reciprocity} 
\label{sec:support-reciprocity}
For a team \(T\) in  \(H^\star\), the value of \(M_T\) is $p_T =|\{e\in E^\star:T_e=T\}|$.
We propose three measures that assign credit to an interaction based on whether at least one, some fraction, or all other team members also reciprocate by appearing as senders. 

\smallskip
\noindent\textbf{Any-member reciprocity.}
A sender--team interaction is reciprocated if \emph{at least one} other team member also appears as a sender. 

\begin{equation}
\label{eq:struct-any}
\mathcal R_{\mathrm{any}}(H^\star)
=
\frac{1}{|E^\star|}
\sum_{e\in E^\star}
\mathbf{1}[p_{T_e}\geq2]
=
\frac{1}{|E^\star|}
\sum_{T\in\mathcal T}
M_T\,\mathbf{1}[p_T\geq2].
\end{equation}

Here, an interaction receives a credit when its sender is not the only member who has ever led (i.e., served as sender) for that team. The score is 0 when every team has only one sender, and 1 when each team has at least two.

\smallskip
\noindent\textbf{Partial team reciprocity.} An interaction gets partial credit according to the fraction of other members that also appear as senders. Since for each sender--team interaction in a team $T$, there are $p_T-1$ other senders among $k_T-1$ remaining members, we define 
\begin{equation}
\label{eq:struct-part}
\mathcal R_{\mathrm{part}}(H^\star)
=
\frac{1}{|E^\star|}
\sum_{e\in E^\star}
\frac{p_{T_e}-1}{k_{T_e}-1} =
\frac{1}{|E^\star|}
\sum_{T\in\mathcal T}
M_T
\frac{p_T-1}{k_T-1}.
\end{equation}
This measure therefore captures the breadth of contribution within teams. It is $0$ when each team has a single contributor and is $1$ when every member of every team contributes. 

\smallskip
\noindent\textbf{All-member reciprocity.} This is the strictest measure. Here, an interaction receives a credit only if \emph{every} member of its team also initiates interactions addressing the team. 
\begin{equation}
\label{eq:struct-all}
\mathcal R_{\mathrm{all}}(H^\star)
=
\frac{1}{|E^\star|}
\sum_{e\in E^\star}
\mathbf{1}[p_{T_e}=k_{T_e}] =
\frac{1}{|E^\star|}
\sum_{T\in\mathcal T}
M_T\,\mathbf{1}[p_T=k_T].
\end{equation}
All three measures lie in \([0,1]\). In fact, even though they differ in the case of group organizations, they all reduce to the graph reciprocity measures defined in Equations~\ref{eq:unweighted-recipricity} and \ref{eq:graph-reciprocity} if all interactions are size two. These measures are primarily designed for $H^\star$, but are still well-defined even for hypergraphs with repeated interactions.

\subsection{Multiplicity-aware team reciprocity}
\label{subsec:multi-reciprocity}
{Although support-based measures remain well-defined on multihypergraphs, they are mainly designed to capture the number of distinct senders within a team.}
They cannot reliably record the frequency with which the members send team-wide interactions. For example, consider a three-member team whose members initiate \(100\), \(1\), and \(1\) interactions, respectively. 
Since each member appears as a sender, all support-based measures assign it maximum reciprocity. But clearly the interaction volume is highly imbalanced, with one member sending almost all interactions.
 We therefore introduce multiplicity-aware measures that match interaction volume exchanged within teams. 

\smallskip
\noindent\textbf{Any-member reciprocity.}
 For a member \(u\), at most \(\min\{m_{T,u},\,M_T-m_{T,u}\}\) of its interactions can be matched by team-interactions sent by \emph{any other} member of the same team. We therefore define,
\[ \mathcal R_{\mathrm{any}}^{\mathrm{m}}(H) = \frac{1}{|E|} \sum_{T \in \mathcal T}\sum_{u\in T} \min\{m_{T,u},M_T-m_{T,u}\}. \]
\smallskip
\noindent\textbf{Partial team reciprocity.}
Teams receive partial credit based on how evenly interaction volume is distributed among team members.
\[ \mathcal R_{\mathrm{part}}^{\mathrm{m}}(H) = \frac{1}{|E|} \sum_{T\in \mathcal T} \frac{2}{k_T-1} \sum_{\substack{u<v\\u,v\in T}} \min\{m_{T,u},m_{T,v}\}. \]
For each pair $(u,v)$, the term $\min\{m_{T,u},m_{T,v}\}$ matches the team-interaction counts between the two members. The factor \(2/(k_T-1)\) normalizes this matching.

\smallskip
\noindent\textbf{All-member reciprocity.}
Here, a team receives a credit each time all its members contribute equally towards the interaction volume. The number of times this happens for a team is \(\min_{u\in T}m_{T,u}\).
\[ \mathcal R_{\mathrm{all}}^{\mathrm{m}}(H) = \frac{1}{|E|} \sum_{T\in \mathcal T} k_T\min_{u\in T}m_{T,u}. \]

All these measures also lie in $[0,1]$.
When every sender--team multiplicity satisfies $m_{T,u}\in\{0,1\}$, the multiplicity-aware measures reduce to the support-based measures:
\[ \mathcal R_{\mathrm{any}}^{\mathrm{m}} = \mathcal R_{\mathrm{any}}, \qquad \mathcal R_{\mathrm{part}}^{\mathrm{m}} = \mathcal R_{\mathrm{part}}, \qquad \mathcal R_{\mathrm{all}}^{\mathrm{m}} = \mathcal R_{\mathrm{all}}. \]

When each interaction is dyadic and team is of the form $T = \{u,v\}$, then $m_{T,u} = w_{uv}$ and $m_{T,v} = w_{vu}$.
All three measures then reduce to the weighted graph reciprocity measure in Equation~\ref{eq:graph-reciprocity}.

\section{Fixed-projection model for group reciprocity}
\label{sec:fix-projection}
The measures in the previous section capture how different members of a team contribute towards the interaction volume. However, one might ask whether the observed group reciprocity scores may already be explained by the lower-order structure alone. For example if certain pairs of nodes reciprocally interact more frequently, this may also increase the likelihood of reciprocal interactions at group level. In that case, do our measures really capture aspects of group structure that extend beyond what the underlying graph already reflects?

To isolate the effect of higher-order structure, we define a space of all hypergraphs
that share the same weighted graph projection as the observed real-world hypergraph.
More specifically, each hypergraph in this space maintains the same sender--recipient interaction count and event size, while only randomizing which recipients appear together in a hyperedge.
We use this constrained space in two ways. First, a uniform distribution over this space gives us a natural null model for testing whether the observed group reciprocity can be explained by the weighted graph projection alone.
Second, we define a parameterized model that varies the preference for group reciprocity, while preserving the same graph projection.

\subsection {A fixed-projection reciprocity model}

Let \( H^{\mathrm{obs}} = \{(s_i,R_i)\}_{i=1}^{M} \) denote the observed (multi)hypergraph
 where \(M=|E|\). We ignore timestamps in this analysis, but retain the index \(i\) labels of hyperedges. With this edge-labeling, two identical hyperedges with different labels remain as distinct event occurrences.
We define the \textbf{edge-labeled fixed-projection space}~as
\begin{equation*}
    \mathcal F_L(H^{\mathrm{obs}}) = \left\{ H=\{(s_i,\widetilde R_i)\}_{i=1}^{M}: \begin{array}{l} |\widetilde R_i|=|R_i| \quad \forall i,\\[2mm] w_{uv}(H)=w_{uv}(H^{\mathrm{obs}}) \quad \forall u,v \end{array} \right\}.
\end{equation*} 
Thus, each hyperedge in $\mathcal F_L(H^{\mathrm{obs}})$ keeps its size and sender, and every sender--recipient count is fixed. 
Consequently, for every \(H\in\mathcal F_L(H^{\mathrm{obs}})\), the weighted graph projection \( G(H)=G(H^{\mathrm{obs}}) \), and therefore \( r_{\mathrm {wt}}(H) = r_{\mathrm {wt}}(H^{\mathrm{obs}}). \)

We now define probability distributions over \(\mathcal F_L(H^{\mathrm{obs}})\). 
A simple uniform distribution $\pi_0(H)
=|\mathcal F_L(H^{\mathrm{obs}})|^{-1}$ gives our \emph{fixed-projection null model}. Under this null, all possible hypergraphs in $\mathcal F_L(H^{\mathrm{obs}})$ are equally likely.
We also define a parameterized model that favors
 different levels of group-reciprocity by exponentially weighting hypergraphs according to their partial team reciprocity score. For an arbitrary hypergraph $H \in \mathcal F_L(H^{\mathrm{obs}})$, define
\[ \Phi(H) = \sum_T \frac{2}{k_T-1} \sum_{\substack{u<v\\u,v\in T}} \min\{m_{T,u},m_{T,v}\} = |E|\,\mathcal R_{\mathrm{part}}^{\mathrm{m}}(H).\]
Then, for a fixed parameter $\beta \in \mathbb{R}$, we define the distribution 
\[ \pi_\beta(H) = \frac{ \exp\{\beta\Phi(H)\} }{ Z_\beta }, \quad \text{where } Z_\beta = \sum_{H'\in\mathcal F_L(H^{\mathrm{obs}})} \exp\{\beta\Phi(H')\}.\]

At \(\beta=0\), $\pi_\beta$ reduces to the uniform fixed-projection null. Positive values of \(\beta\) assign higher probabilities to hypergraphs with higher partial team reciprocity, while negative values favor configurations with lower reciprocity.

\subsection{Markov chain sampling }
\label{sec:mh-sampling}

Direct computation of $Z_{\beta}$ is generally infeasible for large networks. 
We therefore use the Metropolis--Hastings (MH) algorithm~\cite{metropolis1953equation, hastings1970monte} to sample hypergraphs from $\mathcal F_L(H^{\mathrm{obs}})$ by running a Markov chain (MC) whose stationary distribution is \(\pi_\beta\). 

An MC is a stochastic process which moves between states of a space, where the probability of transitioning to the next state depends on the current state. In our setting, each state corresponds to a hypergraph \(H\in\mathcal F_L(H^{\mathrm{obs}})\). 
Starting from the observed hypergraph $H^{\mathrm{obs}}$, we repeatedly propose a `local modification' and use the Metropolis--Hastings rule to either accept the proposed hypergraph or reject it and remain at the current state. Thus, the MC consists of hypergraphs \(H\in\mathcal F_L(H^{\mathrm{obs}})\), where two hypergraphs $H$ and $H'$ are adjacent if we can obtain one from the other by performing the `local modification'. 
The probability to transition to the next adjacent state depends only on the current state and the proposed modification. 
We first describe the local modification that proposes the next hypergraph from a current state. We will then prove this chain converges asymptotically to \(\pi_\beta\). 

\smallskip
\noindent\textbf{Within-sender 2-swap.}
We move between states using a within-sender 2-swap mechanism. Let $H$ denote the current state. For each sender \(s\), let \( I_s=\{i:s_i=s\} \) denote its interaction occurrences. We first select a sender $s$ uniformly at random, and draw two of its hyperedges \(i,j\in I_s\) independently and uniformly. If \(i=j\), or if $i \neq j$ but either \(R_i\setminus R_j\) or \(R_j\setminus R_i\) is empty, then the proposed next state is the current state \(H\). 
Otherwise, we choose \(a\in R_i\setminus R_j\) and \(b\in R_j\setminus R_i\) uniformly and propose swapping their hyperedge memberships to get a new state \(H'\) with   \[ R_i' = (R_i\setminus\{a\})\cup\{b\}, \qquad R_j' = (R_j\setminus\{b\})\cup\{a\}. \]
Each non-trivial 2-swap preserves the fixed-projection constraints. Thus \(H'\in\mathcal F_L(H^{\mathrm{obs}}).\) See Appendix~\ref{app:fixed-projection-proofs} for the detailed proof.

\smallskip
\noindent\textbf{Transition probabilities.}
Let \(q(H,H')\) denote the probability of proposing $H'$ from $H$, using the mechanism above. 
It is not hard to show (see Lemma~\ref{lem:proposal-symmetry} in Appendix~\ref{app:fixed-projection-proofs}) that $q(H,H')=q(H',H)$.

\smallskip
\noindent\textbf{Metropolis--Hastings rule.} Starting from $H$ and given a proposed state $H' \neq H$, the MH rule accepts it with probability:
\begin{equation}
\label{eq:alp}
    \alpha_\beta(H,H') = \min \left\{ 1, \exp\left[ \beta\bigl(\Phi(H')-\Phi(H)\bigr) \right] \right\}.
\end{equation} 

So, the total probability that the Markov chain transitions from $H$ to another state $H'$ is:
\begin{equation} 
\label{eq:Pr}
P_\beta(H,H') = q(H,H')\alpha_\beta(H,H').
\end{equation}
The remaining probability is then assigned to staying at the same state $H$. This can happen if the proposed state is the same as the original state (e.g., if $i = j$, or one of $R_i\setminus R_j$ or $R_j \setminus R_i$ is empty), or if the proposed state $H' \neq H$ but the proposed swap is not accepted by the MH rule.

\smallskip
\noindent\textbf{Theoretical guarantees.}
{In Appendix~\ref{app:fixed-projection-proofs}, we provide pseudocode for our MH process and prove the following result.}
\begin{theorem}

\label{thm:correctness} For every finite \(\beta\), the Markov chain on \(\mathcal F_L(H^{\mathrm{obs}})\) is irreducible, aperiodic and has the unique stationary distribution
\[ \pi_\beta(H) = {e^{\beta\Phi(H)}} \cdot {Z_\beta}^{-1}. \]
Thus, for every initial state \(H_0\in\mathcal F_L(H^{\mathrm{obs}})\), we have $P_\beta^t(H_0,\cdot) \longrightarrow \pi_\beta$ as $t\rightarrow\infty$.
 In particular, when \(\beta=0\), the limiting distribution over the edge-labeled fixed-projection state space is uniform. 
 \end{theorem}

\noindent\textbf{Edge-unlabeled null model.}
Our experiments primarily sample the edge-labeled state space, although our reciprocity measures themselves are invariant to edge labels. We can easily define analogous distributions over the edge-unlabeled space using a multiplicity correction factor. For more details, see Appendix~\ref{sec:app-unlabeled}.

\section{Empirical results for group reciprocity}
\label{sec:empiricalstructural}
We now use the proposed measures to compare group reciprocity observed in real-world networks with those obtained under the projection-preserving null model. Later we examine how group reciprocity varies within the exponential model, while projected graph is fixed.  
Implementations and experimental details are available publicly at: \href{https://github.com/Vedangi/Group-reciprocity-in-higher-order-interactions-networks}{group-reciprocity code}.

\subsection{Datasets and experimental setting}
Our measures are motivated primarily to understand notions of reciprocity in group communications, where the notion of a group is clearly defined (e.g., an email thread) and there is a natural notion of a sender and set of recipients. 
We therefore evaluate group reciprocity primarily on 5 email networks (Email-Eu~\cite{paranjape2017motifs}, Enron, DNC~\cite{kunegis2013konect}, Fauci~\cite{benson2022fauci} and Rados{\l}aw~\cite{michalski2011matching}). We also consider a Twitter mentions network among U.S. Congress members~\cite{miller_2023_8215566,miller2025congressional}, which also captures notions of group communication. Although we are primarily focused on communication networks, our measures can be applied to any hypergraph for which each hyperedge can be associated with one node that acts as a ``leader'' or contributor. We therefore also include experiments on three collaboration networks to see whether we observe similar reciprocity patterns for other notions of leaders (e.g., lead sponsor of a legislative bill~\cite{Fowler-2006-cosponsorship,fowler2007data}, lead authors of a publication on DBLP~\cite{agarwal2016dblp}, or lead artist/musician).

Because our objective is to analyze notions of \textit{group} reciprocity beyond two-way interactions, we exclude dyadic interactions (i.e., size two hyperedges) from the current analysis. We also exclude exceptionally large events, which typically represent broadcast-like events that are not reciprocal in general, and this can influence the overall scores. Thus, we restrict to interactions with team size $3\leq k\leq25$. Table~\ref{tab:dataset-statistics} reports basic statistics for the datasets after applying these filters. For the multiplicity-aware analysis, we retain duplicate hyperedges in the observed hypergraph, and we can see in Table~\ref{tab:dataset-statistics} that repeated interactions are quite common in several datasets. More details on the dataset  and hypergraph constructions are provided in Appendix~\ref{app:datasets}. The data 
preprocessing details are available in the \href{https://github.com/Vedangi/Group-reciprocity-in-higher-order-interactions-networks}{code repository}.

\begin{table}[t]
\centering
\caption{Statistics of datasets and group interactions used in the structural analysis.
\(M\) is the number of analyzed events after restricting to
\(3\leq k\leq25\), and \(|\mathcal T|\) is the number of distinct teams.
Duplicate percentage is the fraction of interactions that repeat.}
\label{tab:dataset-statistics}

\small
\setlength{\tabcolsep}{3pt}

\begin{tabularx}{\columnwidth}{
    l
    >{\raggedright\arraybackslash}X
    rrrrrr
}
\toprule
Domain & Dataset
& \(|V|\) & \(M\) & \(|\mathcal T|\)
& Duplicates (\%) & Mean \(k\) & \(r_{\rm wt}\) \\
\midrule

\multirow{6}{*}{Communication}
& Email-Eu & 878 & 35,717 & 11,646 & 60.5 & 4.90 & 0.328 \\
& Enron & 28,330 & 57,423 & 36,720 & 31.3 & 6.86 & 0.164 \\
& Fauci & 844 & 1046 & 718 & 19.5 & 5.2 & 0.194 \\
& Rados{\l}aw & 135 & 7,906 & 3,014 & 56.4 & 4.83 & 0.296 \\
& DNC & 807 & 5,200 & 2,112 & 46.4 & 4.08 & 0.356 \\
& Twitter (Congress) & 525 & 15,760 & 10,667 & 21.0 & 4.27 & 0.336 \\

\midrule

\multirow{3}{*}{Collaboration}
& Congress-bills & 1,718 & 73,815 & 69,234 & 5.0 & 9.96 & 0.426 \\
& DBLP & 103,579 & 75,387 & 69,182 & 6.8 & 3.94 & 0.056 \\
& Music & 155,012 & 174,200 & 127,306 & 25.8 & 3.48 & 0.060 \\

\bottomrule
\end{tabularx}
\end{table}

\subsection{Group reciprocity beyond graph projection}
\label{subsec:null-results}
We now demonstrate that group reciprocity observed in real-world hypergraphs cannot be explained by the projected graph alone. 
For each dataset, we compare the observed scores with samples from the projection-preserving null model of Section~\ref{sec:fix-projection} at
\(\beta=0\).

\smallskip
\noindent\textbf{Sampling procedure.} We sample from each null distribution using six independent Markov chains. Three chains begin at the observed real-world hypergraph $H$. The other three begin with an alternate hypergraph which is constructed directly from the graph projection of $H$. It has the same weighted graph projection and event sizes, but with randomized recipient groupings. For more information on how it is constructed, see Appendix~\ref{app:alternative-construction}. We use multiple chains and different initializations, so that our results are not entirely dependent on where the MC begins~\cite{gelman1992inference, vats2019multivariate, vehtari2021rank}.

For each chain, we define one sweep as \(L\) proposed 2-swap moves where $L=\sum_{e\in E}|R_e|$. Thus, in one sweep, the number of opportunities to shuffle recipients is proportional to the size of the dataset. This sweep also counts the self-loops. 
The state at the end of one sweep is then recorded as a sample.
We run each chain for 1000 sweeps, and discard the first 250 as burn-in.
For each dataset and measure, we report the mean score over samples retained from the null distribution, along with the \(2.5\)th and \(97.5\)th percentiles of the sampled scores. 
For more details on sampling, see Appendix~\ref{app:mcmc-sampling}.

\begin{figure*}[t]
    \centering
    \includegraphics[width=\textwidth]{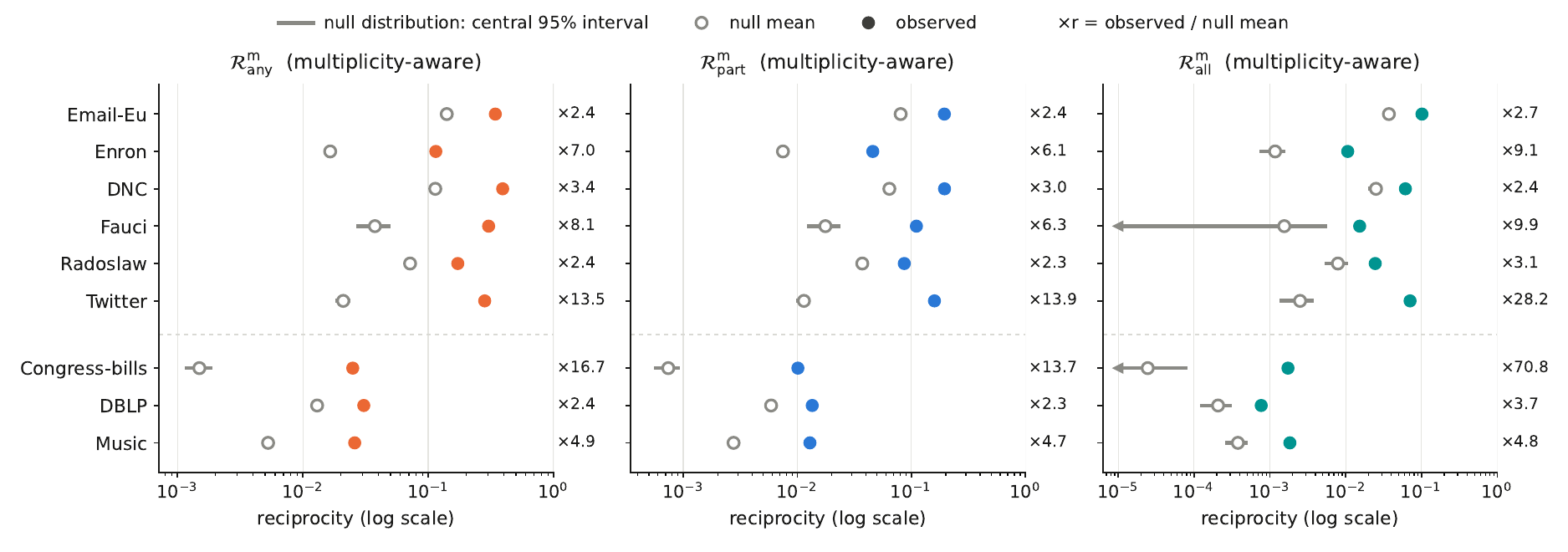}
    \caption{Observed multiplicity-aware team reciprocity versus the
fixed-projection null. Filled markers show observed scores; open
markers and bars show null means with 95\% reference intervals.
Ratios indicate observed scores divided by null means.
}
 \label{fig:forest-multi}
\end{figure*}

\smallskip
\noindent\textbf{Results and discussion.} Figure~\ref{fig:forest-multi} compares the observed reciprocity scores with their corresponding null distributions. Across all nine datasets and all three measures, the observed scores lie well above the 97.5th percentile of the null distribution. 
This shows that preserving the weighted graph representation and event sizes cannot sufficiently reproduce the reciprocity patterns observed within real-world group interactions. It also demonstrates that real-world datasets tend to exhibit much higher levels of group reciprocity than at random (under the given null model). In addition to reporting raw reciprocity scores, we report the observed-to-null ratio $\frac{\mathcal R_{x,\mathrm{obs}}}{\mathbb{E}_0[\mathcal R_x]},$ (see numbers on the right side of plots in Figure~\ref{fig:forest-multi}).  Here $\mathbb{E}_0[\mathcal R_x]$ denotes the mean score computed under the null model. We see a significant separation between observed and random scores both in the communication and collaboration domains, although its magnitude varies. For the partial multiplicity-aware measure, the gap ranges from $2.29$ for DBLP to $13.94$ for Twitter.
The particularly large separation gaps in the ``all-member'' reciprocity measures clearly show how rare it is for teams produced by chance in random configurations, to have every member acting as a sender.   
As one overarching takeaway message, our group reciprocity scores (both on real-world hypergraphs and null models) tend to be much higher for communication networks than that for collaboration networks. This is unsurprising, given that our measures are designed especially for capturing notions of group reciprocity that may exist in group communications and group conversations. We see similar empirical patterns when focusing on support-based measures. See Appendix~\ref{app:support-results}.

\subsection{Varying group reciprocity parameter $\beta$}
We next vary $\beta$ under the exponential model and study how the group organization changes as we increase or decrease the preference for group reciprocity. 
\begin{figure*}[t]
    \centering
\includegraphics[width=\textwidth]{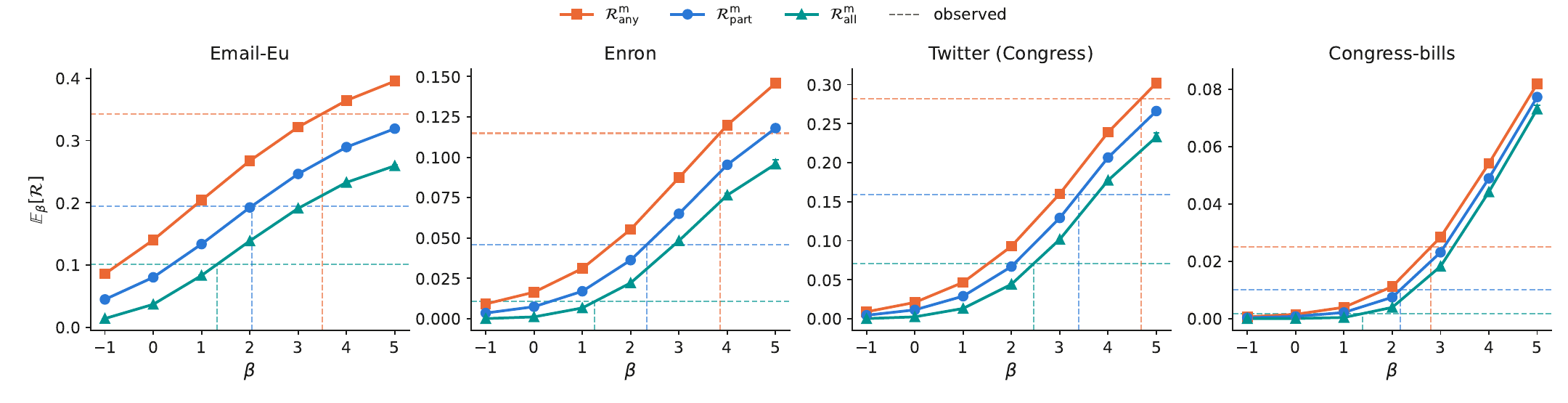}
    \caption{Mean (multiplicity-aware) team  reciprocity versus \(\beta\) under exponential model, using four chains: two initialized at the observed
hypergraph and two at a randomized state. Horizontal dashed lines show
observed scores. \(\beta=0\) corresponds to the uniform null.}
    \label{fig:beta-control}
\end{figure*}
For each dataset and each integer $\beta \in [-1,5]$ we use a similar sampling procedure as discussed previously. Figure~\ref{fig:beta-control} reports the reciprocity scores over the range of \(\beta\) values. We see that $\mathcal R_{\mathrm{part}}^{\mathrm m}$ increases systematically with $\beta$. This matches the expected behavior of the model, which assigns increasing weight on sampling hypergraphs based on the value of $\Phi(H)  = |E|\mathcal R_{\mathrm{part}}^{\mathrm m}(H)$. More interestingly, the any- and all-member reciprocity measures also increase with $\beta$, even though they are not explicitly encoded into the definition of $\Phi$. This shows how the measures effectively capture slightly different but related aspects of the change in higher-order reciprocal organization. 

For each dataset in Figure~\ref{fig:beta-control}, we use a dashed line to indicate the reciprocity measures of the observed real-world hypergraph. This allows us to observe where the true measure of group reciprocity intersects the curve of expected measures as $\beta$ varies. In doing so, we can associate each real-world dataset with a value of the reciprocity parameter $\beta$. These intersection points always occur for values of $\beta > 0$, providing an additional way to see that group reciprocity measures generally exceed a well-defined baseline null measure for group reciprocity ($\beta = 0$) under a fixed projection. Results (included in Appendix~\ref{app:support-results}) for the corresponding analysis on support-based measures show very similar trends.

\section{Predicting reciprocal responses}
\label{sec:predict}
The above structural analysis shows the presence of higher-order reciprocal organization beyond pairwise structure. 
We now test whether this higher-order information helps improve prediction of individual recipients' response behaviors. 

\subsection{Our prediction tasks} Consider a timestamped interaction \(e=(s,R,t)\) where sender $s$ addresses recipient set $R$ at time $t$ with \(|R|\ge 2\), and $T=\{s\}\cup R$. For each
recipient \(v\in R\), we predict whether, for some pre-specified horizon time $h > 0$, recipient $v$ initiates an interaction addressing $s$.

For each pair $\{(s,R,t),v\}$, we define a prediction instance. For each instance, we consider three prediction tasks based on which recipients $v$ includes in its interaction. 
Note that we consider any valid interaction initiated by $v$ within the horizon, not just its first interaction in $(t,t+h]$.
Features for each instance are calculated using interaction history available at time $t$. 

Although our prediction tasks target reciprocal behavior of recipients specifically involved in group interactions, we retain all interactions in the history (including dyadic), when computing features. Dyadic edges carry useful information relevant to the communication pattern between sender and recipient, and hence are not excluded from feature computation.

For each pair $\{(s,R,t),v\}$, we consider three prediction tasks.

\smallskip
\noindent\textbf{Task 1: Any response.} Does $v$ subsequently initiate an interaction that includes the original sender \(s\) among its recipients? The response may address $s$ alone or include additional recipients. Formally, the prediction label for this task can be written as:
    \[
    y_{\mathrm{any}}(e,v;h)
    =
    \mathbb{I}\!\left[
      \exists\,(v,R',t'):
      s\in R',\ t<t'\leq t+h
    \right].
    \]
This task exactly corresponds to predicting a directed reciprocal edge $v \to s$ in a graph projection of all past events, after observing the occurrence of $s\to v$. This is regardless of which other recipients were contacted in that response. Note that a $v \to s$ interaction need not be a previously unseen interaction. We only ask whether an interaction occurs in the future within the interval $(t,t+h]$.

\smallskip
\noindent\textbf{Task 2: Exact-team response.} Does $v$ initiate an interaction addressing all other members of the original team? For email networks, this corresponds to predicting whether an email recipient will send a `reply-all' message. Here the label is
    \[
    y_{\mathrm{exact}}(e,v;h)
    =
    \mathbb{I}\!\left[
      \exists\,(v,R',t'):
      \{v\}\cup R'=T,\ t<t'\leq t+h
    \right].
    \]

This task requires that $s$ as well as all other team members (except $v$) are addressed together, without any additional recipients. It adopts the strictest notion of a reciprocal hyperedge, compared to the previous task. Thus, an \emph{exact-team response} can be an \emph{any response} but the converse need not hold.

\smallskip
\noindent\textbf{Task 3: Group-response mode.} 
    For this task, at a high level we wish to understand: if we condition on knowing that there is some type of response from $v$ back to $s$, is it a group message with at least a specified fraction of the original team?
    More formally, assume that there is a response of the form $(v,R')$ within $(t,t+h]$ where $s \in R'$ and $T' = \{v\}\cup R'$. We define an overlap threshold \(\theta\in(0,1]\), and ask whether $R'$ includes at least one member from $T \setminus \{s\}$, and whether $T'$ sufficiently overlaps with $T$:
    \[
y_{\mathrm{mode}}(e,v;h,\theta)
=
\mathbb{I}\!\left[
\begin{gathered}
  \exists\,(v,R',t')\in\mathcal E:
  \quad s\in R',\quad t<t'\leq t+h,\\
  R'\cap(R\setminus\{v\})\neq\emptyset,
  \qquad \frac{|T'\cap T|}{|T|}\geq\theta
\end{gathered}
\right].
\]

    The instances for this task are restricted to \(y_{\mathrm{any}}(e,v;h)=1\). 
    In our experiments, we use \(\theta=0.5\) which requires the response to contain at least half of the original team.  A label of 1 indicates at least one qualifying group response occurs within the horizon. Label 0 indicates that $v$ sends a response to $s$, but none of its responses satisfy the co-recipient overlap condition.

\subsection{Experiment setup}

We evaluate response prediction on four temporal datasets: Email-Eu, Enron email, DNC email, and Twitter Congress, discarding interactions with size $k_e > 25$.
We evaluate over prediction horizons ranging from 1 to 30 days, except DNC, for which we use horizons of 1 to 5 days due to its smaller size, and shorter validation period. 

\smallskip
\noindent\textbf{Models and evaluation.}
We consider two classifiers: logistic regression (LR) and gradient-boosted
decision trees (LightGBM). For each classifier, dataset, task and horizon, we compare two different sets of features. A \emph{projection} model only uses features derived from graph projection of historical events, and a \emph{projection+group} model additionally incorporates \emph{group} based features. Following the streaming evaluation protocol~\cite{huang2023temporal,rossi2020temporal}, we split prediction instances chronologically at the 50th and 70th percentiles of their timestamps, denoted by $\tau_{50}$ and $\tau_{70}$. For each horizon, we choose only instances whose response windows fall entirely within their assigned periods:
\[
\begin{aligned}
\mathcal{D}_{\mathrm{train}}
    &= \{(e,v):t+h\leq\tau_{50}\}, \quad \mathcal{D}_{\mathrm{val}}
    = \{(e,v):\tau_{50}\leq t,\ t+h\leq\tau_{70}\},\\
\mathcal{D}_{\mathrm{test}}
    &= \{(e,v):\tau_{70}\leq t\leq t_{\max}-h\}.
\end{aligned}
\]
Features associated with an instance will either use properties of this instance seen at time stamp $t$ (e.g., the size of $R$), or properties derived from events that occurred before $t$. 
Here $t_{max}$ is the end of the observation period. We discard instances whose label windows extend beyond the corresponding split boundary. Thus, training labels do not depend on interactions in the validation set, and validation labels do not depend on anything from the test set.

We select hyperparameters using average-precision (AP) on the validation set. 
Once they are set, we refit each model on the combined training and validation data. During testing, these parameters remain fixed, while features can incorporate newly observed historical interactions.
We evaluate performance on the test data using AP, and report the improvement from adding group features as the difference
\(\Delta\mathrm{AP}
=
\mathrm{AP}_{\mathrm{proj.+group}}
-
\mathrm{AP}_{\mathrm{proj.}}.
\)

\smallskip
\noindent\textbf{Feature sets.}
The \emph{projection} feature set contains only features that can be derived from the weighted graph projection constructed using all interactions observed
before \(t\). These include the interaction counts between $s$ and $v$ in both directions, node activity, and their local neighborhood structure. These follow the feature families commonly used in other similar link-prediction studies~\cite{liben2003link, hopcroft2011who}.

The \emph{group} feature set adds five higher-order features capturing current team size, group interaction history between $v$ and $s$, fraction of team members that previously acted as senders in the team, fraction of co-recipients previously contacted by $v$ in group interactions, and a turn-taking feature that describes how often the sender role alternates among its team members.
Full feature definitions and evaluation details are provided in Appendix~\ref{app: prediction-models}.

\subsection{Results and discussion}

\begin{figure*}[t]
    \centering
    \includegraphics[width=\textwidth]{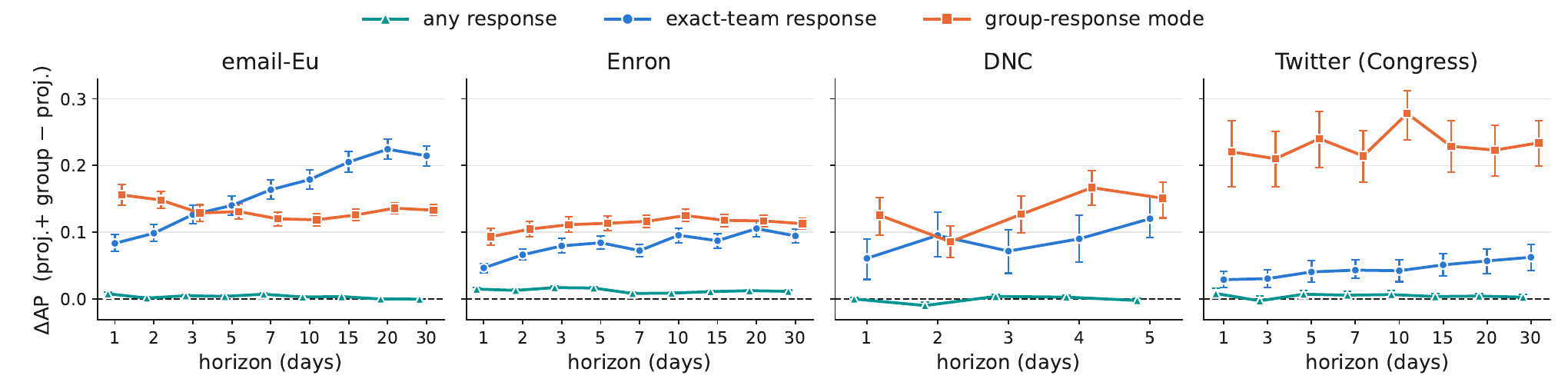}
    \vspace{-15pt}
    \caption{Prediction improvements $\Delta\mathrm{AP}$ and their confidence intervals (CIs) for LightGBM model across different horizons.}
    \label{fig:prediction_horizons_lgbm}
\end{figure*}

\begin{figure*}[t]
    \centering
    \includegraphics[width=\textwidth]{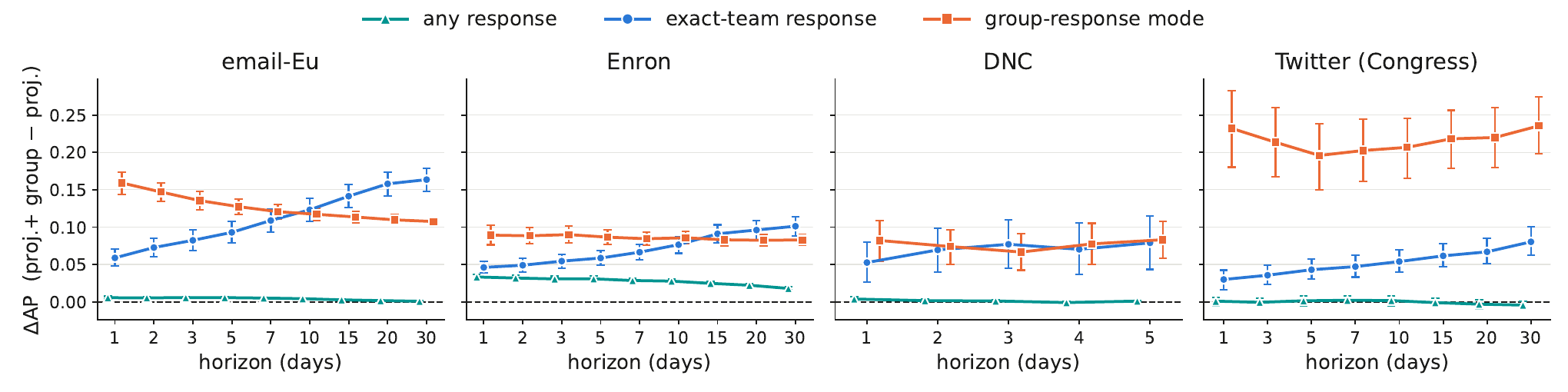}
    \vspace{-15pt}
    \caption{Prediction improvements $\Delta\mathrm{AP}$ and their confidence intervals (CIs) for LR model across different horizons.}
    \label{fig:prediction_horizons_lgr}
\end{figure*}

\noindent\textbf{Group features primarily improve group-response prediction.}
Figures~\ref{fig:prediction_horizons_lgbm} and~\ref{fig:prediction_horizons_lgr}  report
$\Delta\mathrm{AP}$ across different  horizons for
LightGBM and logistic regression, respectively. Across both classifiers, we see that adding group features substantially improves the 
prediction performance for exact-team responses and group-response mode, more than for any-response prediction.

For the `any-response' task, we see that the performance gain of adding group features is consistently small. This pattern is perhaps not surprising, because `any-response' is itself a dyadic target. It only asks whether $v$ contacts $s$, regardless of what other recipients participate. The group structure in this case provides relatively little additional information. 
Tasks (2) and (3), on the other hand, explicitly depend on which recipients appear together in future responses, information that is lost in the graph projection. And these are precisely the tasks for which group features provide larger additional benefit.
These results suggest that higher-order structure provides meaningful information for reciprocal prediction, when the target itself depends on the group organization.

\smallskip
\noindent\textbf{Variation across classifiers and horizons.} The benefit of adding group features generally increases with the horizons, as seen in Email-Eu network, although this pattern is not particularly monotone. This might suggest that historical group-based features help identify teams that reconvene over longer periods. But it might also be the case that as we increase the horizon, the positive label rate also increases, i.e. there are higher chances of encountering a valid response in a longer horizon than in a shorter one. Nonetheless, the benefit of adding group features remains consistent across both exact-team response and group-response mode tasks.

We see similar patterns in performance improvements across both the LightGBM and logistic regression models, although the magnitude of improvement varies across the classifiers.
This suggests that the observed patterns are not specific to boosted trees. The exact magnitude of improvements may still depend on the classifier model.

\noindent\textbf{Variation with team size.} We additionally evaluate performance by the size of the 
team. We typically see a benefit from using higher-order features to predict links associated with small and medium-sized teams. Tables~\ref{tab:size_exact_team} and~\ref{tab:size_exact_team_logreg} show the prediction improvement results for the \emph{exact-response} task across different hyperedge sizes $k=3-5, k=6-10, {\text{and }} k\ge 11$.

\begin{table*}[t]
\centering
\caption{
Prediction improvements for the \emph{exact-team response} task
using \texttt{Logistic Regression}, bucketed by hyperedge size.
Here $k=1+|R|$ is the size of the hyperedge and
$\Delta\mathrm{AP}=\mathrm{AP}_{G+H}-\mathrm{AP}_{G}$.
Each interval is a 95\% event-clustered paired bootstrap confidence
interval, and $n$ is the number of test event--recipient observations
in the bucket.
}
\label{tab:size_exact_team_logreg}
\scriptsize
\setlength{\tabcolsep}{3pt}
\resizebox{\textwidth}{!}{%
\begin{tabular}{lr rl rl rl}
\toprule
& & \multicolumn{2}{c}{$k=3$--$5$}
& \multicolumn{2}{c}{$k=6$--$10$}
& \multicolumn{2}{c}{$k\geq 11$} \\
\cmidrule(lr){3-4}\cmidrule(lr){5-6}\cmidrule(lr){7-8}
Dataset & $h$ & $n$ & $\Delta\mathrm{AP}$ [95\% CI]
& $n$ & $\Delta\mathrm{AP}$ [95\% CI]
& $n$ & $\Delta\mathrm{AP}$ [95\% CI] \\
\midrule
EmailEU
& 1  & 21{,}621 & $+0.0466\;[0.0346,\,0.0597]$
& 10{,}875 & $+0.0716\;[0.0368,\,0.1051]$
& 9{,}329 & $+0.0012\;[-0.0003,\,0.0047]$ \\
& 7  & 21{,}222 & $+0.0825\;[0.0676,\,0.0998]$
& 10{,}673 & $+0.0909\;[0.0474,\,0.1413]$
& 9{,}024 & $+0.0028\;[-0.0004,\,0.0076]$ \\
& 30 & 21{,}222 & $+0.1219\;[0.1052,\,0.1398]$
& 10{,}673 & $+0.1288\;[0.0860,\,0.1756]$
& 9{,}024 & $-0.0052\;[-0.0375,\,0.0050]$ \\
\addlinespace
Enron
& 1  & 25{,}854 & $+0.0194\;[0.0117,\,0.0279]$
& 27{,}045 & $+0.0871\;[0.0643,\,0.1156]$
& 48{,}044 & $+0.0578\;[0.0384,\,0.0842]$ \\
& 7  & 25{,}854 & $+0.0372\;[0.0281,\,0.0479]$
& 27{,}045 & $+0.1223\;[0.0994,\,0.1486]$
& 48{,}044 & $+0.0688\;[0.0454,\,0.1030]$ \\
& 30 & 25{,}854 & $+0.0771\;[0.0634,\,0.0931]$
& 27{,}045 & $+0.1256\;[0.1034,\,0.1511]$
& 48{,}044 & $+0.0684\;[0.0454,\,0.0971]$ \\
\addlinespace
DNC
& 1  & 3{,}054 & $+0.0426\;[0.0152,\,0.0732]$
& 1{,}352 & $+0.0323\;[-0.0178,\,0.1041]$
& 203 & $-0.0629\;[-0.3277,\,-0.0042]$ \\
& 3  & 2{,}822 & $+0.0645\;[0.0339,\,0.0970]$
& 1{,}209 & $+0.0374\;[-0.0192,\,0.0937]$
& 173 & $-0.0601\;[-0.2765,\,0.0081]$ \\
& 5  & 2{,}457 & $+0.0594\;[0.0158,\,0.0927]$
& 994 & $+0.0219\;[-0.0275,\,0.0706]$
& 132 & $-0.0219\;[-0.0772,\,0.0039]$ \\
\addlinespace
Twitter
& 7  & 8{,}158 & $+0.0143\;[0.0012,\,0.0305]$
& 2{,}423 & $+0.0084\;[-0.0049,\,0.0227]$
& 4{,}618 & $+0.0042\;[-0.0096,\,0.0338]$ \\
& 30 & 7{,}357 & $+0.0398\;[0.0234,\,0.0584]$
& 2{,}147 & $+0.0193\;[0.0027,\,0.0554]$
& 4{,}377 & $+0.0136\;[-0.0052,\,0.0663]$ \\
& 60 & 6{,}526 & $+0.0551\;[0.0374,\,0.0802]$
& 1{,}867 & $+0.0072\;[-0.0150,\,0.0364]$
& 3{,}588 & $+0.0169\;[-0.0078,\,0.0938]$ \\
\bottomrule
\end{tabular}%
}
\vspace{2pt}
\end{table*}

\begin{table*}[t]
\centering
\caption{
Hyperedge-size-bucketed improvement for the \emph{exact-team response}
task using \texttt{LightGBM}.
}
\label{tab:size_exact_team}
\scriptsize
\setlength{\tabcolsep}{3pt}
\resizebox{\textwidth}{!}{%
\begin{tabular}{lr rl rl rl}
\toprule
& & \multicolumn{2}{c}{$k=3$--$5$}
& \multicolumn{2}{c}{$k=6$--$10$}
& \multicolumn{2}{c}{$k\geq 11$} \\
\cmidrule(lr){3-4}\cmidrule(lr){5-6}\cmidrule(lr){7-8}
Dataset & $h$ & $n$ & $\Delta\mathrm{AP}$ [95\% CI]
& $n$ & $\Delta\mathrm{AP}$ [95\% CI]
& $n$ & $\Delta\mathrm{AP}$ [95\% CI] \\
\midrule
EmailEU
& 1  & 21{,}621 & $+0.0712\;[0.0586,\,0.0852]$
     & 10{,}875 & $+0.1101\;[0.0675,\,0.1688]$
     & 9{,}329  & $+0.0205\;[-0.0034,\,0.0824]$ \\
& 7  & 21{,}222 & $+0.1326\;[0.1180,\,0.1478]$
     & 10{,}673 & $+0.1740\;[0.1202,\,0.2403]$
     & 9{,}024  & $+0.1154\;[0.0292,\,0.2647]$ \\
& 30 & 21{,}222 & $+0.1766\;[0.1619,\,0.1922]$
     & 10{,}673 & $+0.2163\;[0.1635,\,0.2754]$
     & 9{,}024  & $+0.0295\;[0.0079,\,0.0696]$ \\
\addlinespace
Enron
& 1  & 25{,}854 & $+0.0224\;[0.0147,\,0.0301]$
     & 27{,}045 & $+0.0613\;[0.0464,\,0.0758]$
     & 48{,}044 & $+0.0567\;[0.0360,\,0.0782]$ \\
& 7  & 25{,}854 & $+0.0389\;[0.0308,\,0.0484]$
     & 27{,}045 & $+0.0854\;[0.0668,\,0.1058]$
     & 48{,}044 & $+0.1283\;[0.0942,\,0.1642]$ \\
& 30 & 25{,}854 & $+0.0736\;[0.0618,\,0.0852]$
     & 27{,}045 & $+0.0778\;[0.0546,\,0.1007]$
     & 48{,}044 & $+0.1040\;[0.0696,\,0.1364]$ \\
\addlinespace
DNC
& 1  & 3{,}054 & $+0.0582\;[0.0261,\,0.0885]$
     & 1{,}352 & $-0.0059\;[-0.0730,\,0.0642]$
     & 203     & $-0.0621\;[-0.1804,\,-0.0298]$ \\
& 3  & 2{,}822 & $+0.0535\;[0.0196,\,0.0877]$
     & 1{,}209 & $+0.0377\;[-0.0131,\,0.0919]$
     & 173     & $-0.0187\;[-0.2862,\,0.0386]$ \\
& 5  & 2{,}457 & $+0.0995\;[0.0683,\,0.1349]$
     & 994     & $+0.0541\;[0.0072,\,0.1114]$
     & 132     & $-0.0162\;[-0.1281,\,0.0245]$ \\
\addlinespace
Twitter
& 1 & 8{,}317 & $+0.0101\;[-0.0027,\,0.0230]$
     & 2{,}483 & $+0.0130\;[-0.0120,\,0.0499]$
     & 4{,}631 & $-0.0073\;[-0.0579,\,0.0024]$ \\
     
& 7  & 8{,}158 & $+0.0163\;[0.0050,\,0.0315]$
     & 2{,}423 & $+0.0179\;[-0.0649,\,0.0839]$
     & 4{,}618 & $-0.0028\;[-0.0185,\,0.0012]$ \\
& 30 & 7{,}357 & $+0.0291\;[0.0080,\,0.0488]$
     & 2{,}147 & $+0.0265\;[-0.0244,\,0.0903]$
     & 4{,}377 & $+0.0159\;[-0.0030,\,0.1180]$ \\

\bottomrule
\end{tabular}%
}
\vspace{2pt}
\end{table*}

\section{Conclusions and future work}

We study whether group structure adds information about reciprocity beyond the pairwise structure.  We propose three measures that quantify whether any, some fraction, or all team members reciprocate within their groups. Across real-world communication and collaboration networks, they capture reciprocal organization beyond the pairwise representation. Our prediction experiments further show that adding group features provides limited gains in determining whether a recipient responds to the sender, but is particularly useful in predicting when the response involves other team members. 

Several directions remain open. Our structural measures describe sharing of sender roles within teams but do not consider temporal order. 
Incorporating timing and sequencing could help identify responses to previous interactions and reveal how team members take turns participating. Extending the measures to partially overlapping groups could also help characterize participation as team membership changes. 
Our prediction labels identify whether a recipient interacts with the sender or the team within a specified horizon. These need not be direct replies to the original message. Future work could involve using conversation threads, or message content and participants' roles or affiliations for more precise evaluation.

\section*{Acknowledgments}
This material is based upon work supported by the Air Force Office of Scientific Research under award
number FA9550-25-1-0151, and by the Army Research Office under ARO award number W911NF‐24-1-0156. The views and conclusions contained in this document are those of the authors and should not be interpreted as representing the official policies, either expressed or implied, of the Army Research Office
or the U.S. Government. This project is also supported in part by the U.S. Department of Energy, Office of Science, Office of Advanced Scientific Computing Research under the project RAMSHORN: Randomized Algorithms for Massive, Scientific, Higher-Order Relational Networks, Award Number DE-SCL0000093.

\section*{LLM usage} LLMs were used to assist with code implementation, figure generation and improving the presentation of the manuscript. All results, figures and experiments were
reviewed and verified by the authors, who assume full responsibility for the content of this paper. 

\bibliographystyle{plain}
\bibliography{references}

\appendix

\section{Proofs for fixed-projection Markov chain}
\label{app:fixed-projection-proofs}

\begin{algorithm}
\caption{Fixed-projection Metropolis--Hastings sampler}
\label{alg:fixed-projection-mh}
\begin{algorithmic}[1]
\Require Initial state \(H\in\mathcal F_L(H^{\mathrm{obs}})\),
\(\beta\), number of updates \(N\)

\State \(I_s \gets \{i:s_i=s\}\) for each sender \(s\); \(\mathcal S_2 \gets \{s:|I_s|\geq 2\}\)
\If{\(\mathcal S_2 = \emptyset\)}\State Return $H$ 
    \EndIf
\For{\(t=1,\ldots,N\)}

    \State Select \(s\in\mathcal S_2\) uniformly
    \State Select \(i,j\in I_s\) independently and uniformly

    \If{(\(i=j\)) or \((R_i\setminus R_j=\emptyset\) or \(R_j\setminus R_i=\emptyset)\)}
        \State Record the next state \(H \gets H\) 
        \State \textbf{continue}
    \EndIf

    \State Select \(a\in (R_i\setminus R_j)\), \(b\in (R_j\setminus R_i)\) indep.\ and uniformly

    \State Construct \(H'\) by setting
    \[
    R_i'=(R_i\setminus\{a\})\cup\{b\},
    \qquad
    R_j'=(R_j\setminus\{b\})\cup\{a\}
    \]

    \State \(\Delta\Phi\gets\Phi(H')-\Phi(H)\)

    \State \(\alpha\gets
    \min\{1,\exp(\beta\Delta\Phi)\}\)

    \State With probability \(\alpha\), record the next state \(H\gets H'\)

\EndFor

\State \Return recorded states
\end{algorithmic}
\end{algorithm}

We now provide formal proofs for results in
Section~\ref{sec:fix-projection}. 

\begin{lemma}[Projection invariance]
\label{lem:proj-invariance}
Each within-sender 2-swap  preserves the size of every hyperedge and all sender--recipient weights \(w_{uv}\). Hence each proposed state lies in \(\mathcal F_L(H^{\mathrm{obs}}).\)
\end{lemma}

\begin{proof}

Consider a swap between two hyperedges \(i,j\in I_s\), where
\(a\in R_i\setminus R_j\) and \(b\in R_j\setminus R_i\). 
After the swap, \(a\) moves from \(R_i\) to \(R_j\),
while \(b\) moves from \(R_j\) to \(R_i\), so
$w_{sa}(H')=w_{sa}(H)$ and 
$w_{sb}(H')=w_{sb}(H)$.
The sender of each interaction as well as all other sender-recipient counts remain unchanged. 
Thus, $w_{uv}(H')=w_{uv}(H)$ for all $u,v$.
Since each modified hyperedge loses and gains one recipient, we know 
$|R_i'|=|R_i|$ and $|R_j'|=|R_j|$.
Thus, all constraints defining \(\mathcal F_L(H^{\mathrm{obs}})\) are satisfied.
\end{proof}

\begin{lemma}
\label{lem:proposal-symmetry}
For any two distinct neighboring states
\(H,H'\in\mathcal F_L(H^{\mathrm{obs}})\),
the proposal probabilities for 2-swap,  satisfy
$q(H,H')=q(H',H)$.
\end{lemma}
\begin{proof}

   Suppose \(H'\) is obtained from \(H\) by selecting sender \(s\),
its hyperedges  \(i,j\in I_s\), and swapping the two recipients $a\in A:=R_i\setminus R_j$, and $b\in B:=R_j\setminus R_i$.
The resulting recipient sets in $H'$ are
\[
R_i'=(R_i\setminus\{a\})\cup\{b\},
\qquad
R_j'=(R_j\setminus\{b\})\cup\{a\}.
\]
In the new state, $R_i'\setminus R_j'
=
(A\setminus\{a\})\cup\{b\}$ and
$R_j'\setminus R_i'
=
(B\setminus\{b\})\cup\{a\}
$
Therefore, $|R_i'\setminus R_j'|=|A|$, and $|R_j'\setminus R_i'|=|B|$.
A reverse 2-swap can then select \(b\) from
\(R_i'\setminus R_j'\) and \(a\) from
\(R_j'\setminus R_i'\) and recover state \(H\).
The probabilities of selecting the sender $s$ and
the two interactions $i$ and $j$ are identical in the forward and
reverse directions. Even the probabilities of selecting recipients $a$ and $b$ of a sender are
\(
\frac{1}{|A|\,|B|}
\)
in both directions. Hence
\(
q(H,H')=q(H',H).
\)
\end{proof}

\begin{proposition}[Connectedness]
\label{prop:chain-connected}
For every pair of states $H, \hat{H} \in \mathcal F_L(H^{\mathrm{obs}})$, it is possible to convert $H$ into $\hat{H}$ using a finite sequence of within-sender 2-swaps. Thus, the Markov Chain is strongly connected.
\end{proposition}

\begin{proof}
Fix sender \(s\). Consider a binary matrix that represents all interactions where $s$ is the sender node in the initial state $H$:
\[
B^{(s)}\in\{0,1\}^{|I_s|\times |V|}, \quad \text{ where } B^{(s)}_{iv}
=
\mathbf{1}[v\in R_i].
\]
Here rows correspond to edge-labeled hyperedges and columns
correspond to all of the sender's recipients. The row sum of row \(i\) is the hyperedge size, and the column sum corresponds to the total number of interactions from $s$ to another node $v$:
\[
\textstyle \sum_{v \in V} B^{(s)}_{iv}=|R_i| \quad \text{ and } \quad \sum_{i\in I_s}B^{(s)}_{iv}=w_{sv}.
\]
Let $\hat{B}^{(s)}$ be analogously defined, but for the hypergraph $\hat{H}$ which we are trying to reach by applying a finite sequence of 2-swaps to $H$. 
Observe that $B^{(s)}$ and $\hat{B}^{(s)}$ have the same row and column sums, which are in fact preserved for every hypergraph in $F_L(H^{\mathrm{obs}})$. 
Classical fixed-margin results show that any two binary matrices with the same row and column sums are connected by a sequence of \(2\times2\) interchanges
\cite{ryser1957,kannan1999simple}.
Such an interchange is of the form
\[
\textstyle \begin{pmatrix}
1&0\\
0&1
\end{pmatrix}
\longleftrightarrow
\begin{pmatrix}
0&1\\
1&0
\end{pmatrix},
\]
for two rows \(i,j\) and two columns \(a,b\). This corresponds exactly to applying a within-sender 2-swap on
$a\in R_i\setminus R_j$ and $b\in R_j\setminus R_i$.
In other words, converting $B^{(s)}$ into $\hat{B}^{(s)}$ using a finite sequence of \(2\times2\) interchanges is equivalent to converting the set of interactions with sender $s$ in $H$ into the set of interactions with sender $s$ in $\hat{H}$. By classical results, this can be accomplished in a finite number of swaps for each $s$. By applying this swapping procedure for each sender $s$, we convert $H$ into $\hat{H}$ using a finite sequence of swaps.
\end{proof}

\begin{corollary}[Irreducibility]
\label{cor:irreducible}
For every finite \(\beta\in\mathbb{R}\), the Metropolis--Hastings chain is
irreducible on \(\mathcal F_L(H^{\mathrm{obs}})\).
\end{corollary}

\begin{proof}
    We know that every state is connected to every other state in \(\mathcal F_L(H^{\mathrm{obs}})\), by a sequence of valid 2-swaps where each swap between two adjacent states $H$ and $H'$ has a positive proposal probability $q(H,H')$. For a finite \(\beta\), the Metropolis--Hastings acceptance probability is strictly positive for every neighboring pair \(H,H'\). Thus, every state can be reached from every other state in the chain with a positive transition probability, proving irreducibility.
\end{proof}

\begin{proposition}[Detailed balance]
\label{prop:detailed-balance}
    The Metropolis--Hastings transition kernel \(P_\beta\) satisfies detailed
balance with respect to
\[
\pi_\beta(H)
=
\exp\{\beta\Phi(H)\}\cdot {Z_\beta}^{-1}.
\]
In other words, for all \(H,H'\in\mathcal F_L(H^{\mathrm{obs}})\),
\[
\pi_\beta(H)P_\beta(H,H')
=
\pi_\beta(H')P_\beta(H',H).
\]
    
\end{proposition}

\begin{proof}
For two distinct neighboring states, we know that 
\[
P_\beta(H,H')
=
q(H,H')
\min\left\{
1,
\frac{\pi_\beta(H')}{\pi_\beta(H)}
\right\}.
\]
Combined with $q(H,H')=q(H',H)$ (Lemma~\ref{lem:proposal-symmetry}), we have
\[
\begin{aligned}
\pi_\beta(H)P_\beta(H,H')
&=
\pi_\beta(H)q(H,H')
\min\left\{
1,
\frac{\pi_\beta(H')}{\pi_\beta(H)}
\right\}\\
&=
q(H,H')
\min\{\pi_\beta(H),\pi_\beta(H')\}\\
&=q(H',H)
\min\{\pi_\beta(H),\pi_\beta(H')\}\\
&=\pi_\beta(H')P_\beta(H',H).
\end{aligned}
\]
Both these transition probabilities are $0$ for non-neighboring states. Thus detailed balance holds
for all pairs of states.
\end{proof}

\begin{corollary}
\label{cor:stationarity}
    The distribution $\pi_\beta$ is stationary for $P_\beta$.
\end{corollary}
\begin{proof}
Denote $\mathcal{F} = \mathcal F_L(H^{\mathrm{obs}})$. For a fixed $H' \in \mathcal{F}$ we have
\[
\begin{aligned}
\sum_{H \in \mathcal F} \pi_\beta(H)P_\beta(H,H')
&=
\sum_{H \in \mathcal F}  \pi_\beta(H')P_\beta(H',H)\\
&=
\pi_\beta(H')
\sum_{H \in \mathcal F}  P_\beta(H',H)=
\pi_\beta(H').
\end{aligned}
\]
Therefore, $\pi_\beta P_\beta=\pi_\beta$.
\end{proof}

\begin{lemma}
 \label{lem:aperiodicity}
For every finite \(\beta\in\mathbb{R}\), the MH
chain is aperiodic.
\end{lemma}
\begin{proof}
For a selected sender \(s\in\mathcal S_2\) where \( \mathcal S_2=\{s:|I_s|\geq2\}\), the sampler draws two
interactions \(i,j\in I_s\) independently and uniformly. Hence
$
\Pr(i=j\mid s)
=\tfrac{1}{|I_s|}.
$
When \(i=j\), no swap is performed and the chain remains in its current
state.
Now since the sender is selected uniformly from \(\mathcal S_2\), for every
state \(H\),
\[
P_\beta(H,H)
\geq
\frac{1}{|\mathcal S_2|}
\sum_{s\in\mathcal S_2}
\frac{1}{|I_s|}
>0.
\]
Thus it is possible to return to the same state \(H\) in one transition. Hence,
$
1\in
\{t\geq1:P_\beta^t(H,H)>0\},
$
where $t$ is the number of transitions and $P_\beta^t(H,H)>0$ is the probability that $H$ returns to its own state after $t$ transitions.
Thus, the period of \(H\) is
\(
d(H)
=
\gcd\{t\geq1:P_\beta^t(H,H)>0\}
=
1,
\)
so the chain is aperiodic.
If \(\mathcal S_2=\emptyset\), every sender has at most one interaction.
In this case,
\(\mathcal F_L(H^{\mathrm{obs}})\) contains a single state and the chain is
then trivially aperiodic.
\end{proof}

\begin{theorem}[convergence]
\label{thm:ergodic-convergence}
For a finite \(\beta\), the MH chain has a unique stationary distribution \(\pi_\beta(H)\). For every initial state
\(H_0\in\mathcal F_L(H^{\mathrm{obs}})\): 
$\lim_{t\rightarrow\infty}
P_\beta^t(H_0,H)
=
\pi_\beta(H)$ \text{for every }
$H\in\mathcal F_L(H^{\mathrm{obs}})$.
\end{theorem}

\begin{proof}
The state space is finite. By
Corollary~\ref{cor:irreducible}, the chain is irreducible. A finite irreducible Markov chain has a unique stationary distribution. 
By Lemma~\ref{lem:aperiodicity}, 
the chain is aperiodic. By
Corollary~\ref{cor:stationarity}, \(\pi_\beta\) is stationary.
A finite irreducible and aperiodic Markov chain converges to the stationary
distribution from every initial state.
\end{proof}
\begin{corollary}[Uniform null]
\label{cor:uniform-null}
At \(\beta=0\), the stationary distribution is uniform over $F_L(H^{\mathrm{obs}})$, i.e.,
$\pi_0(H)
=
{|\mathcal F_L(H^{\mathrm{obs}})|}^{-1}$.
\end{corollary}
\begin{proof}
At \(\beta=0\), we have $\exp\{\beta\Phi(H)\}=1$
for every \(H\in \mathcal{F} = \mathcal F_L(H^{\mathrm{obs}})\). Therefore, $\textstyle Z_0
=
\sum_{H\in\mathcal F}1
=
|\mathcal F_L(H^{\mathrm{obs}})|$.
Substituting the definition of \(\pi_\beta\) gives the result.
\end{proof}

\section{Dataset Description and Hypergraph Construction}
\label{app:datasets}

We now describe the nine real-world datasets used in our experiments
and how we construct their \emph{single-sender directed multihypergraph}
representations. 

\smallskip
\noindent\textbf{Communication networks.} Here we consider five email datasets. In each dataset, nodes represent
individuals, and a directed hyperedge represents an
email from its sender to its set of recipients.
\begin{itemize}
    \item \textbf{Email-Eu.}
    This dataset records email communications among members of a large
    European research institution over a period of 803 days.
    We use the \texttt{email-Eu-core-temporal} dataset available through
    the Stanford Network Analysis Project (SNAP).

    \item \textbf{Enron.}
    This dataset consists of email communications among employees
    of the Enron Corporation between 1999 and 2003.
    We use the temporal email network available through the Koblenz
    Network Collection (KONECT).

    \item \textbf{DNC.}
    This dataset is derived from the Democratic National Committee
    email archive released in 2016.
    We use the temporal sender--recipient network available through
    KONECT.

    \item \textbf{Radoslaw.}
    This dataset records email communications within a manufacturing
    company.
    We use the temporal email network available through KONECT.

    \item \textbf{Fauci.}
    This dataset is derived from the publicly released email
    correspondence of Anthony Fauci.
    We construct one directed hyperedge for each email, using its
    sender and the union of its To and CC recipient sets.
\end{itemize}

For Email-Eu, Enron, DNC, and Radoslaw, the original data consists of timestamped pairwise interactions of the form $(s,v,t)$.
We reconstruct group interactions by combining records that share
the same sender and timestamp. Here, we assume that records with a common sender and
timestamp correspond to recipients of the same email.

\textbullet{ } \textbf{Twitter (Congress).}
We use the Congressional Tweets dataset, which contains tweets posted
by official Twitter accounts of members of the U.S.\ Congress between
January 2020 and June 2022. Each tweet contains user mentioned using $@$ is
represented as a directed hyperedge. Here the tweet author is the
sender and the mentioned accounts form the recipient set. We normalize usernames to lowercase, remove self-mentions and repeated
mentions within a tweet. Reply tweets are recorded as tweets with the original author added to the list of mentioned users.

\smallskip
\noindent\textbf{Collaboration networks.}
Here construct single-sender
directed hypergraphs by designating
one participant as the sender based on their role as the leader in the collaboration.
\begin{itemize}
    \item \textbf{Congress-bills.} In this dataset, nodes represent members of Congress, and each
bill corresponds to a directed hyperedge in which the primary sponsor
is the sender and the cosponsors form the recipient set. The event timestamp corresponds to the date of the bill.
    \item \textbf{DBLP.} Here, nodes represent authors, and each publication corresponds to a directed
hyperedge. We designate the first-listed author as the sender and the
remaining authors as recipients.
    \item \textbf{Music.} We construct a collaboration network from the MusicBrainz database
dumps, where nodes represent musical artists and each hyperedge is a music collaboration. The first main artist is designated as the sender whose recipient set includes featured artists. These corresponds to artist names with expression,
such as ``feat.'', ``featuring'', or ``ft.''. The event timestamp is given by the earliest known release date of
the recording.
\end{itemize}

\subsection{Hypergraph built from  graph projection}
\label{app:alternative-construction}
We construct a hypergraph from a fixed graph-projection using a greedy randomized approach. For each sender $s$, we first collect its outgoing neighbors $N^{+}(s)$, and their edge weights in the graph projection. Note that this weight is the number of times $s$ has contacted the recipient. We also record the sizes of hyperedges in which $s$ appears as a sender.
We then fill hyperedges' recipient sets independently for each sender, processing hyperedges in decreasing order of its size. We fill each hyperedge by sampling recipients without replacement from $N^{+}(s)$, with a probability proportional to its edge weight in the projection. Once a recipient is assigned to a hyperedge, we decrease its remaining weight by one. In case nodes have the same weight, ties are broken randomly.

Since this is a randomized procedure, it is possible to reach a state where the length of the chosen hyperedge exceeds the number of distinct recipients remaining. We then repeat the randomized procedure up to 25 times for that sender. If it still fails to generate hyperedges with distinct nodes, we fall back to a simple greedy approach. In this method, we greedily fill a hyperedge with the available recipients having the largest remaining weights, and break ties randomly if necessary. 
This process makes sure that the generated hypergraph has the same weighted graph projection and also preserves the number of interactions along with their sizes.

\section{Sampling edge-unlabeled hypergraphs}
\label{sec:app-unlabeled}
Similar to the approach used in~\cite{abuissa2026dinghy}, 
let \(U=\ell 2u(H)\) denote the edge-unlabeled hypergraph corresponding to the edge-labeled $H$. We denote \(L(U)=|\ell2u^{-1}(U)| \) to be the number of all edge-labeled representations corresponding to $U$. 
If we assign each edge-labeled hypergraph a weight \[ \pi_{\beta,L}^U(H) \propto \frac{e^{\beta\Phi(\ell 2u(H))}}{L(\ell 2u(H))}, \] then we get an unlabeled state with $\pi_\beta^U(U)\propto e^{\beta\Phi(U)}$.
Since the proposal probability is symmetric,  this adds the factor of ${L(U)}/{L(U')}$ to the acceptance probability ratio. 

\section{Support-based experiments and analysis}
\label{app:support-results}

For the \textbf{support based analysis}, we apply the same sampling procedure discussed in Section~\ref{sec:empiricalstructural} but initialize the chains from the
support hypergraph \(H^\star\). Three chains begin at $H^\star$ while the three remaining chains begin from independently randomized configurations with the same projection and event sizes as $H^\star$. Note that even if we start at $H^\star$, where hyperedges are distinct, the recipient shuffling process may create duplicate hyperedges in later states. We retain these states as is without further deduplication of hyperedges at every state. The support-based measures remain well-defined in this case. In particular, a team's credit is weighted by $M_T$ (the number of hyperedges associated with team $T$), while the denominator remains fixed at $\sum_{T\in \mathcal T} M_T = |E^\star|$.

\begin{figure*}[t]
    \centering
    \includegraphics[width=\textwidth]{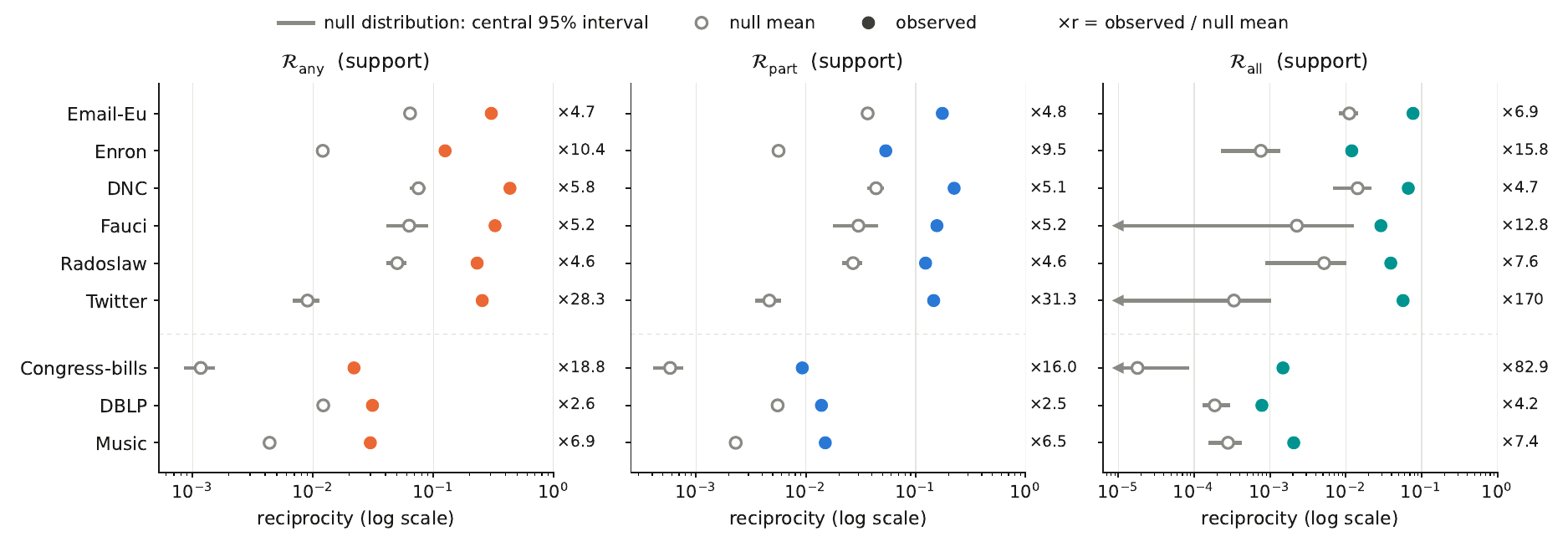}
    \caption{Observed support-based team reciprocity versus the
fixed-projection null. Filled markers show observed scores; open
markers and bars show null means with 95\% reference intervals.
Ratios indicate observed scores divided by null means.
}
 \label{fig:forest-support-app}
\end{figure*}

\begin{figure*}[t]
    \centering
\includegraphics[width=\textwidth]{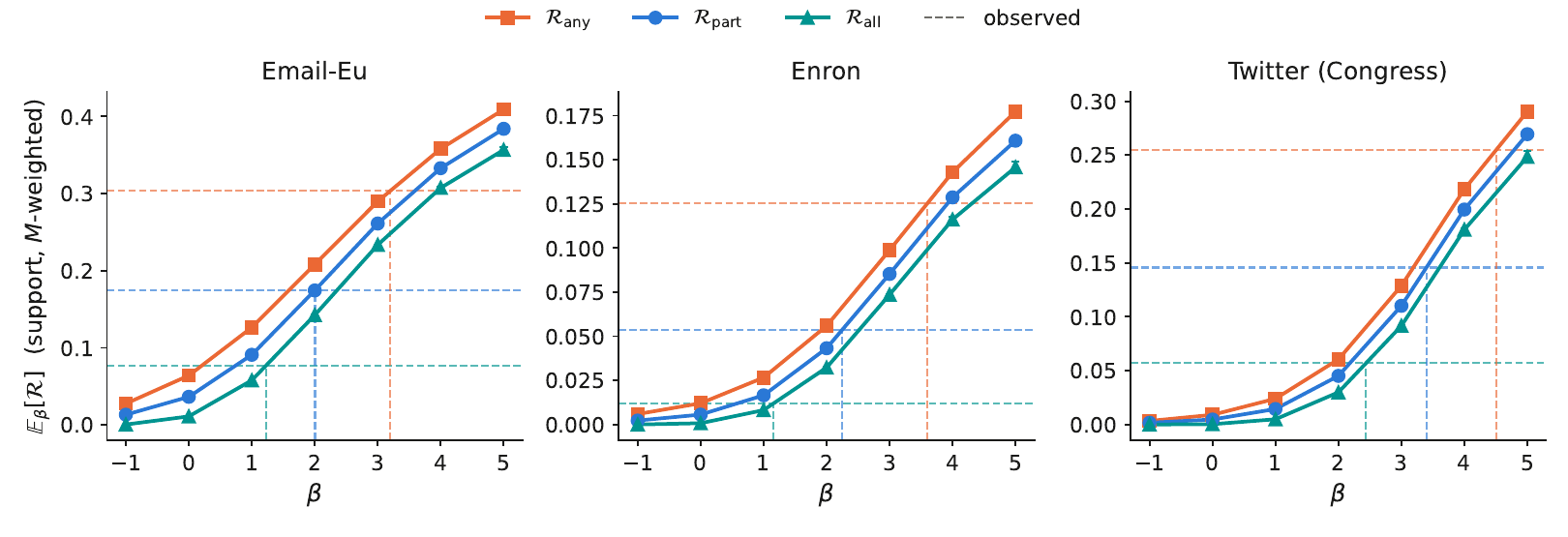}
    \caption{Mean support-based team reciprocity versus \(\beta\) under exponential model, using four chains: two initialized with the observed support hypergraph and two at a randomized state. Horizontal dashed lines show
observed scores. \(\beta=0\) corresponds to the uniform null.}
    \label{fig:beta-control-support}
\end{figure*}

Figure~\ref{fig:forest-support-app} shows the corresponding comparison of fixed-projection null models with support hypergraphs of observed datasets. We observe the same patterns as the multiplicity-aware measures. Across all dataset and reciprocity measures, the observed values lie above the corresponding null distributions.
Figure~\ref{fig:beta-control-support} shows the corresponding results under
the parameterized model. As \(\beta\) increases, the support-based
reciprocity measures also increase, with the observed values occurring for
the positive values of \(\beta\). This
mirrors the behavior of the multiplicity-aware measures we saw earlier.

\section{Tracing the reciprocity in Markov chains}
\label{app:mcmc-sampling}

\begin{figure*}[t]
    \centering
    \includegraphics[width=\textwidth]{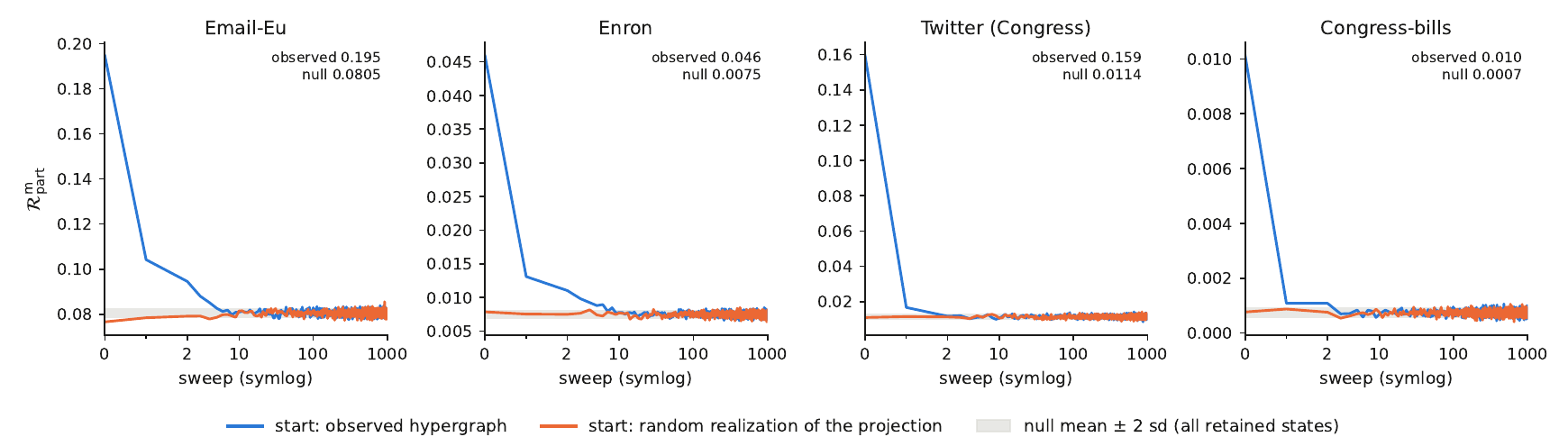}
    \vspace{-15pt}
    \caption{Partial multiplicity-aware team reciprocity along null-model chains
initialized from the observed hypergraph and an alternative
fixed-projection configuration.}
    \label{fig:relaxation}
\end{figure*}

\begin{figure*}[t]
    \centering
    \includegraphics[width=\textwidth]{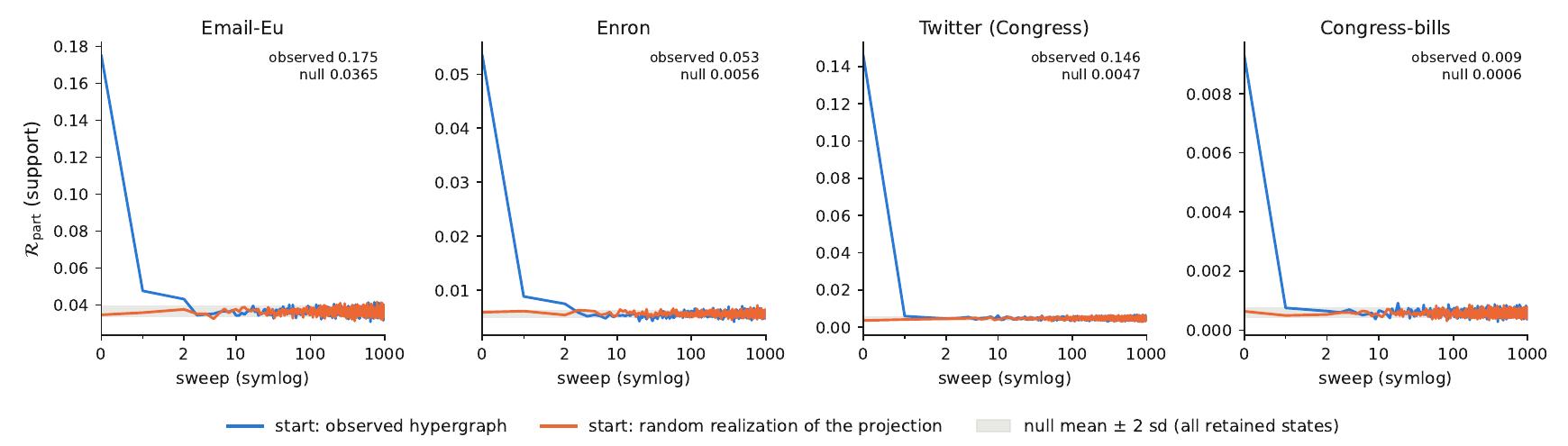}
    \vspace{-15pt}
    \caption{Partial support-based team reciprocity along null-model chains
initialized from the observed support hypergraph and an alternative
fixed-projection configuration.}
    \label{fig:relaxation-support}
\end{figure*}

Figures~\ref{fig:relaxation} and~\ref{fig:relaxation-support} tracks the partial team reciprocity scores as we randomize the recipient groupings with 2-swap shuffling. For each dataset, the blue line represents a Markov chain initialized from the real-world hypergraph, while the orange line corresponds to the chain initialized with the random hypergraph constructed from the graph projection (as discussed in Section~\ref{app:alternative-construction}). 

In Figure~\ref{fig:relaxation}  we see that the reciprocity score observed on the real-world hypergraph decreases as we proceed with the shuffling mechanism. After approximately 10 sweeps, both the trajectories tend to fluctuate over similar ranges. The same 
behavior is observed for the support-based partial reciprocity in
Figure~\ref{fig:relaxation-support}. Although this does not prove that the chain mixes over the full state space, it suggests that the chain's behavior depends on its initial states, especially when initialized with the observed hypergraph. We therefore discard the initial samples, and also use the randomized hypergraph as an additional start state when computing the statistics reported in the main paper.

\section{Details on prediction models and evaluations}
\label{app: prediction-models}

We use gradient-boosted decision trees implemented in \texttt{lightgbm} and and logistic regression (LR) implemented in \texttt{scikit-learn}. For both classifiers, we use 
\texttt{class\_weight=balanced} to account for label imbalance. 
For LightGBM, we select the number of leaves from \(\{15,31,63\}\) using AP on validation set. We fix the learning rate at \(0.03\), minimum leaf size at \(30\), the row-subsampling fraction at \(0.85\) and feature-subsampling fraction at \(0.9\).  We select the number of boosting iterations by
early stopping on validation AP, with a maximum of
2,000 iterations and patience of 100. For LR classifier, we use \(L_2\) penalty and select the regularization \(C\in\{0.1,1,10\}\) using validation AP.

\noindent\textbf{Uncertainty estimation.} We estimate the uncertainty in \(\Delta\mathrm{AP}\) with a bootstrap approach~\cite{davison1997bootstrap,deen2020clusterbootstrap}. We resample test events $(s,R,t)$ with replacement, and retain all prediction instances associated with each sampled event. We sample $N$ such test events, where $N$ is the total number of events present in the test period. We then evaluate both feature sets on the same resampled test set, and compute $\Delta\mathrm{AP}$. We repeat this procedure 2000 times and report the empirical $95\%$ confidence intervals for $\Delta\mathrm{AP}$s.

\smallskip
\noindent\textbf{Features.}
In Table~\ref{tab:prediction-features} we list of all graph and hypergraph features used in prediction experiments; $w_{u\to v}(t)$ corresponds to number of communications directed from $u$ to $v$ before time $t$. These features are calculated for each pair $(\{s,R,t\},v)$  where $v\in R$. 
The set of features computed from the graph projection begin with $\texttt{f\_}$, while those from the directed hypergraph begin with $\texttt{h\_}$.

\begin{table*}[t]
\caption{Graph-based and group-based features used for reciprocal-link prediction.
}
\label{tab:prediction-features}
\setlength{\tabcolsep}{4pt}
\renewcommand{\arraystretch}{1.08}
\begin{tabular}{@{}p{0.20\textwidth}p{0.76\textwidth}@{}}
\toprule
Feature & Definition \\
\midrule
\multicolumn{2}{@{}l}{\textit{Graph-projection features }}\\
\addlinespace[2pt]

\texttt{f\_fwd}, \texttt{f\_rev}
& Previous forward interactions \(w_{s\to v}(t)\) and reverse interactions
\(w_{v\to s}(t)\), resp. between $s$ and $v$. \\

\texttt{f\_recip}
& Binary graph-reciprocity indicator
\(\mathbb{I}[w_{v\to s}(t)>0]\). \\

\texttt{f\_balance}
& Bidirectional balance 
\(\max\{w_{s\to v},w_{v\to s}\}/(w_{s\to v}+w_{v\to s})\);
set to \(0.5\) when there is no prior traffic~\cite{chowdhary2023temporal}. \\

\texttt{f\_pair\_pErec}
& Fraction of consecutive prior events involving the pair \(\{s,v\}\) in which
the sender changed~\cite{chowdhary2023temporal}. \\

\texttt{f\_pair\_latency}
& Mean elapsed time between prior sender flips on \(\{s,v\}\);
set to \(0\) if no such flip has occurred~\cite{chowdhary2023temporal}. \\

\texttt{f\_outdeg\_s}, \texttt{f\_indeg\_v}
& Number of distinct prior recipients of \(s\),
\(| N^+(s;t)|\), and distinct prior senders to \(v\),
\(| N^-(v;t)|\). \\

\texttt{f\_cn}
& Number of common neighbors in the undirected graph projection,
\(| N(s;t)\cap N(v;t)|\). \\

\texttt{f\_mn\_in}, \texttt{f\_mn\_out}
& Numbers of common incoming and outgoing neighbors:
\(| N^-(s;t)\cap N^-(v;t)|\) and
\(| N^+(s;t)\cap N^+(v;t)|\). \\

\texttt{f\_jaccard\_in}, \texttt{f\_jaccard\_out}
& Jaccard similarities of the incoming- and outgoing-neighbor sets;
set to \(0\) when the corresponding union is empty~\cite{liben2003link}. \\

\texttt{f\_adamic\_adar}
& Directed Adamic--Adar score over common incoming neighbors:
\(\sum_{z\in N^-(s;t)\cap N^-(v;t)}
1/\log| N^-(z;t)|\), restricted to nodes with
\(| N^-(z;t)|>1\)~\cite{liben2003link}. \\

\texttt{f\_status\_s}, \texttt{f\_status\_v}
& Broadcaster-to-receiver status of \(x\in\{s,v\}\):
\(\log((d_w^+(x;t)+1)/(d_w^-(x;t)+1))\)~\cite{cheng2011predicting}. \\

\texttt{f\_status\_gap}
& Relative status \(\texttt{f\_status\_s}-\texttt{f\_status\_v}\). \\

\texttt{f\_2step\_sv}, \texttt{f\_2step\_vs}
& Numbers of directed two-paths \(s\to z\to v\) and
\(v\to z\to s\), respectively~\cite{cheng2011predicting}. \\

\texttt{f\_rc}
& Reciprocity within the common neighborhood:
\(|CN\cap\operatorname{recip}(s)|
 +|CN\cap\operatorname{recip}(v)|\)~\cite{sett2018exploiting}. \\

\midrule
\multicolumn{2}{@{}l}{\textit{Group features}}\\
\addlinespace[2pt]

\texttt{h\_rsize}
& Current team size \(k=1+|R|\). \\

\texttt{h\_gir}
& Fraction of reverse interactions \(v\to s\) that occurred in group events,
\(w^H_{v\to s}(t)/w_{v\to s}(t)\)\\

\texttt{h\_team\_turntaking}
& Among consecutive prior events involving the exact team
\(T=\{s\}\cup R\), the fraction in which the sender changed. \\

\texttt{h\_team\_leaders}
& Fraction of team members that previously led an event involving exactly
\(T\): \(|\{\text{past leaders of }T\}|/k\). \\

\texttt{h\_r4\_lead}
& Fraction of the other members of \(T\) that were previously contacted by \(v\)
in at least one group event:

\(|\operatorname{led\text{-}by}(v)\cap(T\setminus\{v\})|/(k-1)\). \\

\bottomrule
\end{tabular}

\vspace{2pt}
\parbox{\textwidth}{\footnotesize
Here, \(N^+(x;t)\) and \(N^-(x;t)\) are the directed out- and
in-neighborhoods of $x$. Then  \(N(x;t)= N^+(x;t)\cup N^-(x;t)\), 
\(CN=N(s;t)\cap N(v;t)\) and
\(\operatorname{recip}(x;t)= N^+(x;t)\cap N^-(x;t)\). Define 
\(d_w^+(x;t)=\sum_y w_{x\to y}(t)\) and
\(d_w^-(x;t)=\sum_y w_{y\to x}(t)\).
}
\end{table*}

\end{document}